\documentclass[preprint,12pt,authoryear]{elsarticle}
\usepackage[margin=1in]{geometry}
\usepackage[T1]{fontenc}
\usepackage[utf8]{inputenc}
\DeclareUnicodeCharacter{2212}{\ensuremath{-}}
\usepackage{lmodern}
\usepackage{amsmath,amssymb}
\usepackage{graphicx}
\usepackage{array,calc,longtable,booktabs}
\usepackage{needspace}
\usepackage{xurl}
\usepackage[hidelinks]{hyperref}
\pdftrailerid{}

\biboptions{authoryear}
\makeatletter
\def\ps@pprintTitle{\let\@oddhead\@empty\let\@evenhead\@empty
  \def\@oddfoot{\hfill\thepage\hfill}\let\@evenfoot\@oddfoot}
\makeatother
\begin{document}
\begin{frontmatter}
\title{Three-body electroviscosity of screened-repulsive spheres: Sign reversal beyond effective hard-sphere mapping}
\author[uic]{Julian Olszewski\fnref{eq}}
\author[uic]{Zijian Liu\fnref{eq}}
\author[uic]{Jie Xu\corref{cor}}
\ead{jiexu@uic.edu}
\cortext[cor]{Corresponding author.}
\fntext[eq]{These authors contributed equally.}
\affiliation[uic]{organization={Department of Mechanical and Industrial Engineering, University of Illinois Chicago},
  city={Chicago}, state={IL}, country={USA}}
\begin{abstract}
Effective hard-sphere mapping predicts a positive cubic viscosity coefficient for charge-stabilized colloids. We hypothesize that changing the range of screened electrostatic repulsion can reverse its sign even when the pair viscosity coefficient is held fixed. We solve the three-particle Smoluchowski problem numerically for screened-Coulomb spheres at constant mobility using a variational formulation. We compare the calculated coefficients with Brownian dynamics simulations and structure-factor theories and assess the influence of far-field hydrodynamic interactions. Five states sharing the same pair viscosity coefficient yield cubic coefficients ranging from about \(-173\) to \(+115\), whereas effective hard-sphere mapping predicts \(+515\) for all five. At a contact energy of \(300\,k_BT\), the sign reverses near \(\kappa a=2.6\), where \(a\) is the particle radius and \(\kappa^{-1}\) is the screening length. A scaling symmetry predicts the observed crossover across a hundredfold range of contact energies. The estimated triplet correction energy varies by only 1.2\% across the five matched states. The sign reversal arises primarily from changes in the pair-superposition and third-particle source contributions as the repulsion steepens.
\end{abstract}
\end{frontmatter}
\section{Introduction}\label{introduction}

For a dilute suspension of uncharged rigid spheres, the relative zero-shear viscosity increases linearly with particle volume fraction \(\phi\) through the Einstein term \(5\phi/2\) \citep{einstein1906, einstein1911}. At order \(\phi^2\), hydrodynamic stresslets and shear-induced changes in the pair distribution both contribute \citep{batchelor1972, batchelor1977}. For charged spheres, distortion of an individual particle's ion cloud produces the primary electroviscous effect \citep{smoluchowski1916, rubiohernandez2004}. Electrostatic repulsion between particles increases the pair contribution to viscosity, giving the secondary electroviscous effect \citep{krieger1976, russel1976}.

For a sphere of radius \(a\), the ratio \(\kappa a\) compares the radius with the Debye screening length \(\kappa^{-1}\). Increasing \(\kappa a\) shortens the range of the repulsion. For steep repulsion, the pair viscosity defines an effective hard-sphere radius that can greatly exceed \(a\) \citep[Sec. 4]{russel1978}. At higher concentrations, a diameter set where the repulsion equals the thermal energy gives only partial collapse of charged-sphere rheology \citep{russel2009} onto hard-sphere data \citep{dekruif1985}. Here we choose the effective radius to reproduce the dilute pair viscosity. Two states with the same pair coefficient \(c_2\) then have the same effective radius, even if their repulsions differ in range. The coefficient \(c_3\) of \(\phi^3\) tests whether this description also captures the influence of a third particle.

The two-body Smoluchowski equation under shear has been solved for hard spheres without hydrodynamic interactions (HI) \citep{blawzdziewicz1993} and for screened-Coulomb spheres \citep{riva2022}. Pair-level viscosity calculations for hard spheres cover monodisperse systems with HI \citep{cichocki1988} and without HI \citep{cichocki1991}, as well as bimodal suspensions \citep{wagner1994}. At higher concentrations, theories of the shear-distorted microstructure use closures for the forces exerted by surrounding particles \citep{russelgast1986, lionberger1997jcp, nazockdast2012}. One approach approximates the triplet distribution by a product of pair distributions \citep{kirkwood1935}. Simulations have tested this approximation for hard spheres at rest and under shear \citep{yurkovetsky2006}.

Two structure-factor approximations allow us to compare the pair and cubic coefficients separately. Ronis derived the zero-shear configurational viscosity of screened-Coulomb suspensions from a fluctuating diffusion equation \citep[Eqs. (13b), (14a)]{ronis1986}. Expanding the equilibrium structure factor in density yields both the pair and cubic coefficients. For a second comparison, we use the mode-coupling stress kernel of \citet[Eq. (40)]{banchio1999} with a simplified version of the relaxation used by \citet{verberg1997}. We evaluate both expressions without hydrodynamic interactions (no-HI) to isolate the influence of the interaction potential.

Direct calculations of the cubic viscosity coefficient have focused on hard spheres. \citet{thomas1991} and \citet{cichocki2003} computed three-body hydrodynamic and high-frequency viscosity contributions, and \citet{wajnryb1997} derived formal expressions for the three-body term. At constant mobility, \citet{olszewski2026} obtained a conditional positive cubic Brownian coefficient for hard spheres using a pair-adjoint energy formulation of the irreducible triplet correction. Applying that coefficient at the effective radius predicts a positive \(c_3\) for every state with the same \(c_2\).

We vary the screening length and adjust the contact energy to keep \(c_2\) fixed. We solve the three-particle problem for each state and separate the contributions to \(c_3\) to identify which terms control its sign. We then examine how far-field hydrodynamic interactions and changes in ionic strength during dilution affect the comparison with experiment.

\section{Model and method}\label{model-and-method}

\subsection{Pair coefficient and normalization}\label{pair-coefficient-and-normalization}

Let \(\eta_s\) denote the solvent viscosity, \(D_0=k_BT/(6\pi\eta_s a)\) the single-sphere diffusivity, \(\rho\) center-to-center separation in particle radii, and \(u=U/k_BT\) the dimensionless potential. The screened-Coulomb potential reads
\begin{equation}
u(\rho)=G\,\frac{2}{\rho}\exp[-\kappa a(\rho-2)],\qquad
G=\frac{Z^2\ell_B}{2a(1+\kappa a)^2}=\frac{a}{2\ell_B}\,\psi^2,
\end{equation}
where \(Z\) is the effective charge number, \(\ell_B\) is the Bjerrum length, and \(\psi=Z\ell_B/[a(1+\kappa a)]\) is the linearized surface potential in thermal units. The potential is fully soft and applies at all separations; for comparison, we also examine inverse-power repulsion \((2/\rho)^n\) \citep{heyes1994}.

We traverse four paths in the plane of contact energy and screening ratio: fixed contact energy (constant effective surface potential), fixed effective charge, saturated effective charge, and fixed pair viscosity. At high bare charge, nonlinear counterion condensation saturates the effective charge \citep{bocquet2002, trizac2002}. For an isolated sphere in a 1:1 electrolyte, we use Ohshima and co-workers' approximation for the apparent surface potential at charge saturation, as tested by \citet[Eqs. (13), (14) and Fig. 1]{bocquet2002}.
\[\psi_{\rm sat}=\frac{8(1+\kappa a)}{1+2\kappa a}.\]
It is accurate above unit screening and defines the saturated path \(G\propto\psi_{\rm sat}^2\), against \(G\propto(1+\kappa a)^{-2}\) at fixed effective charge. We normalize the saturated path to \(G=300\) at \(\kappa a=2.6\), where \(\psi_{\rm sat}\approx4.65\) and \(\ell_B/a\approx0.036\). As \(\kappa a\) increases from 2.4 to 3, the saturated contact energy falls from about \(306\,k_BT\) to \(291\,k_BT\), so fixed contact energy closely tracks charge saturation near the sign reversal.

The zero-shear Brownian viscosity admits the dilute virial-like expansion
\begin{equation}
\frac{\eta_B}{\eta_s}=c_2\phi^2+c_3\phi^3+O(\phi^4),
\qquad \phi=\frac{4\pi}{3}n_p a^3 ,
\end{equation}
where \(n_p\) is the particle number density and \(c_2\) and \(c_3\) are the pair and cubic Brownian coefficients. At constant mobility without HI, the direct Brownian stress vanishes \citep{batchelor1977}, and \(\eta_B\) comes solely from the configurational stress of interparticle forces \citep{russel1978, brady1993}. Following the steep-repulsion asymptotic of \citet[Sec. 4, Eq. (40)]{russel1978}, the pair coefficient defines an effective hard-sphere radius \(b_\eta\) and scaled variables for Brownian dynamics:
\[B=\frac{b_\eta}{a}=\left(\frac{c_2}{2.4}\right)^{1/5}, \qquad x=\phi B^3.\]
In these excluded-volume variables, the normalized viscosity obeys
\begin{equation}
y=\frac{B\eta_B}{\eta_s x^2}=2.4+c_3'x+c_4'x^2+\cdots,\qquad
c_3'=c_3/B^8,\qquad c_4'=c_4/B^{11}.
\end{equation}
Combining this pair-level effective radius with the hard-sphere cubic coefficient of \citet[Proposition 1 and Eqs. (26), (28)]{olszewski2026} yields the effective-radius mapping
\[c_3^{\mathrm{HS}}=1.8267 B^8, \qquad \mathcal R^{\mathrm{HS}}=\frac{c_3^{\mathrm{HS}}}{c_2^{8/5}}=0.4501.\]
This mapped prediction is strictly positive for any repulsive pair viscosity, assuming that the hard-sphere physical triplet correction coincides with its finite-energy weak solution and that the remote remainder vanishes. Figure 1 illustrates the three-particle shear geometry alongside two screened-Coulomb potentials tuned to the same effective radius \(B=2.024\).

The screened-Coulomb family carries a scaling symmetry. With \(t=\kappa a\,\rho\) and \(Q=2G\kappa a\,e^{2\kappa a}\), Eq. (1) becomes \(u=Q\,e^{-t}/t\), so two states with equal \(Q\) differ only in length scale. At constant mobility the continuum pair and triplet problems then give \(c_2=(\kappa a)^{-5}C_2(Q)\) and \(c_3=(\kappa a)^{-8}C_3(Q)\) (SI Sec. S4). Each root \(Q_*\) of \(C_3\) defines a curve \(Q=Q_*\). Along that curve, both \(\kappa aB\) and the magnitude of the logarithmic slope at effective contact, \(-d\ln u/d\ln\rho|_{\rho=2B}=1+2\kappa aB\), are constant.

\begin{figure}[tbp]
\centering
\includegraphics[width=0.95\linewidth]{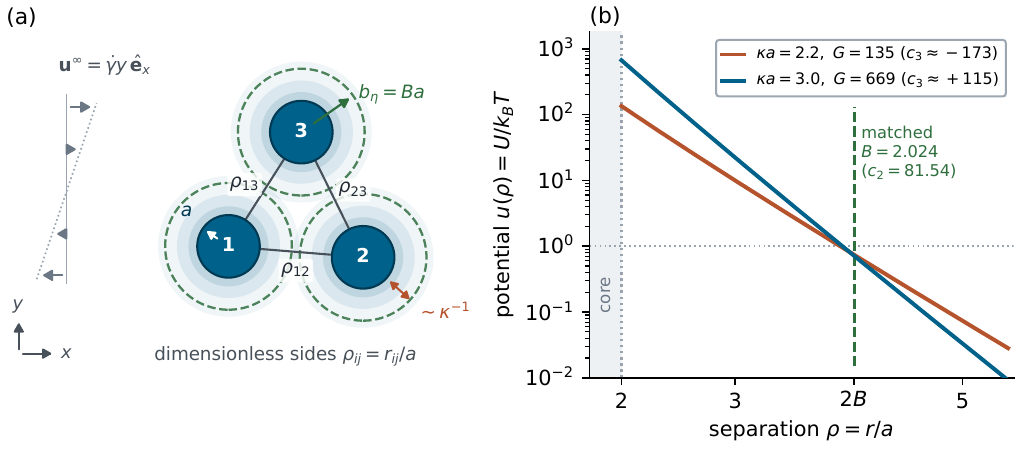}
\caption{Three-particle geometry and matched-pair screened potentials. (a) Three spheres of radius $a$ (filled blue) in simple shear $\mathbf{u}^\infty=\dot{\gamma}y\,\hat{\mathbf{e}}_x$, with screening halos of range $\kappa^{-1}$, effective hard-sphere shells of radius $b_\eta=Ba$ (dashed green circles), and dimensionless separations $\rho_{ij}=r_{ij}/a$. (b) Two screened-Coulomb potentials from Eq. (1) sharing $c_2=81.54$ and effective contact $\rho=2B=4.048$ (dashed vertical line), yielding opposite cubic signs at softer ($\kappa a=2.2$) and steeper ($\kappa a=3.0$) screening.}
\label{fig:geometry}
\end{figure}

\subsection{Three-body correction}\label{three-body-correction}

In pair-adjoint form, the cubic Brownian coefficient decomposes as
\begin{equation}
c_3=c_3^K+K(X+D),\qquad K=\frac{81}{192\pi^2}.
\end{equation}
Here \(c_3^K\) is the Kirkwood pair-superposition contribution \citep{kirkwood1935, olszewski2026}, \(X=\langle f_3^K,E\rangle\) contracts the superposition field with the triplet residual source \(E\), and \(D=\ell(\chi)=\mathcal E(\chi,\chi)\) is the correction energy. The correction field \(\chi\) satisfies the weak problem \(\mathcal E(\chi,F)=\ell(F)\), with \(\ell(F)=\langle F,E\rangle\) and Dirichlet form \(\mathcal E(F,V)=\langle\sum_i W\nabla_i F,\nabla_i V\rangle\). Here \(W=\exp[-\sum_{i<j}u(\rho_{ij})]\) is the equilibrium weight and \(\langle\cdot,\cdot\rangle\) averages over triangle shapes and orientations (Supporting Information, SI Sec. S1).

For any admissible trial field \(v\), the Ritz functional \(2\ell(v)-\mathcal E(v,v)\) provides a continuum lower bound on \(D\). The gap between this lower value and \(D\) equals the squared dual norm of the residual \(r_v(F)=\ell(F)-\mathcal E(v,F)\). Retaining radial dilation and overall rotation in the Dirichlet energy \citep[SI Sec. S2.4]{olszewski2026} gives the pointwise lower bound for translation-invariant, rotation-covariant symmetric traceless fields:
\begin{equation}
\sum_i |\nabla_i F|^2 \ge 3|\partial_R F|^2+\frac{18}{R^2}|F|^2,\qquad
R^2=\rho_{12}^2+\rho_{13}^2+\rho_{23}^2 .
\end{equation}
Weighting this relaxed energy by \(W\) separates the dual-norm problem into scalar boundary-value problems along rays of fixed triangle shape. Minimizing the Ritz value plus the relaxed residual norm over a restricted trial family yields the upper endpoint.

Interpreting these calculations requires separating the mathematical weak problem from physical suspension rheology. The two variational inequalities bound the weak coefficient \(D\) when the source \(E\) is continuous on the weighted energy space and the trial fields retain finite relaxed residual norm on the full domain. Identifying the weak coefficient with the physical dilute Smoluchowski coefficient requires both that the fluid selects the finite-energy weak solution and that the remote pair-adjoint remainder vanishes; we adopt both hypotheses from the hard-sphere benchmark without proof for soft potentials. A full derivation from the many-particle problem would require four conditions: (H1) a stationary dilute hierarchy with order-by-order marginals, and (H2) collision regularity and uniform clustering of the triplet remainder, including close-pair escape. It would also require (H3) a subquadratic pair quadrupole and (H4) valid exchange of thermodynamic, zero-shear, long-time, and dilute limits. Beyond these theoretical conditions, the constant-mobility pair model omits hydrodynamic stresslets, dynamic ion clouds, and charge regulation.

Separately, the tabulated intervals are numerical endpoints rather than certified continuum enclosures. We evaluate the variational functionals using finite-order quadrature, a largest-side cutoff \(\rho_{\max}\), discrete ray solves, and pre-assigned tail allowances (SI Sec. S2). A finite ray-space supremum can underestimate the continuum dual norm, eigenvalue filtering can break strict nesting between trial families, and outward rounding does not capture omitted quadrature or tail errors. The sign conclusions rest on the numerical sensitivity tests below, complemented by one computer-assisted positive weak-problem witness identified in Sec. 3.2.

\textbf{Computational tools.} We used Claude Opus 5.5 and Fable 5.2 (Anthropic, through Claude Code) and GPT-6.2 (OpenAI, through Codex) to assist with code development and execution of numerical calculations. We also used GPT-6.3 through Codex to prepare and test the reproducibility scripts. Deterministic solvers evaluated the variational functionals, Brownian dynamics simulations generated the stress correlations, and plotting scripts produced the figures.

\section{Cubic coefficient with constant mobility}\label{cubic-coefficient-with-constant-mobility}

\subsection{Equal pair viscosity, different cubic coefficients}\label{equal-pair-viscosity-different-cubic-coefficients}

Spheres sharing an identical pair viscosity can still exhibit cubic coefficients of either sign (Figure 2). Matching the pair coefficient 81.54 from the state \((\kappa a,G)=(2.6,300)\) across screening ratios 2.2, 2.4, 2.8, and 3 yields five states that share effective radius \(B=2.024\) and differ only in screening steepness. Computed with the 114-mode Ritz and 79-mode upper trial families (SI Sec. S1), their cubic coefficients run from roughly −173 to +115 as screening steepens, far below the mapped hard-sphere value 515 (Table 1). Even at screening ratios 2.4 and 2.8, the intervals stand more than 60 units away from zero on opposite sides, dwarfing the numerical sensitivities assessed below. At the end members \(\kappa a=2.2\) and 3, an independent re-assembly of the 79-mode problem with separately integrated static terms moves no endpoint by more than 0.005 (SI Sec. S2.4). Within this pair-potential model, matching the pair viscosity fixes neither the magnitude nor the sign of \(c_3\).

\begin{figure}[tbp]
\centering
\includegraphics[width=0.92\linewidth]{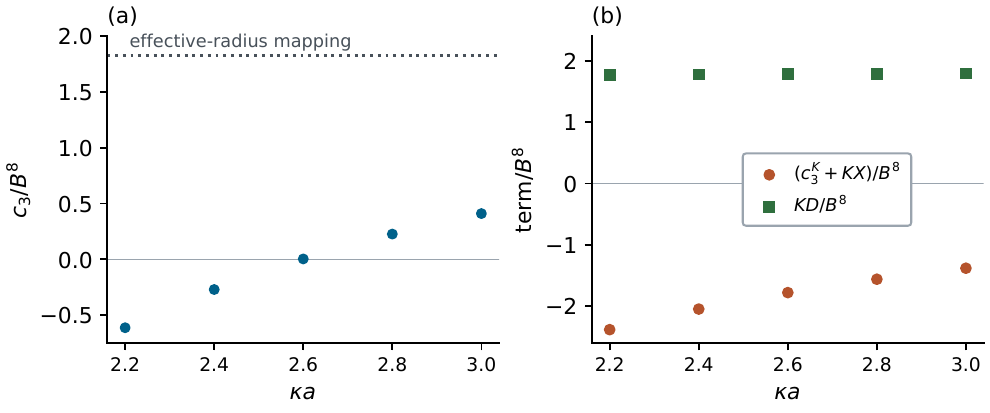}
\caption{Normalized cubic Brownian coefficient along equal-pair-viscosity states ($c_2=81.54$, $B=2.024$) at constant mobility. Computed with the 114/79 trial family at $\rho_{\max}=240$ and 960. (a) Numerical endpoints of $c_3/B^8$ (vertical bars, smaller than markers) compared with the effective-radius hard-sphere mapping 1.8267 (dotted line). (b) Superposition and source contribution $(c_3^K+KX)/B^8$ (circles) alongside the correction energy $KD/B^8$ (squares, plotted at interval midpoints) as contact energy increases from $135\,k_BT$ ($\kappa a=2.2$) to $669\,k_BT$ ($\kappa a=3.0$).}
\label{fig:matched}
\end{figure}

Decomposing \(c_3\) isolates the physical origin of this sign reversal. Across all five matched-pair states, the positive correction energy \(KD\) stays tightly clustered between 497 and 506, and its interval midpoint changes by 1.2\% (Figure 2b). Meanwhile, the negative superposition and source sum climbs monotonically from roughly −670 to −390 as screening sharpens. For these single-range states, the pair coefficient largely determines the dissipative triplet relaxation, whereas the softness of the repulsion controls the geometric forcing through pair superposition and the third-body source. Steepening the potential at fixed effective radius drives the cubic coefficient upward toward the hard-sphere limit.

\subsection{Screening at fixed contact energy and along charge paths}\label{screening-at-fixed-contact-energy-and-along-charge-paths}

At fixed contact energy \(G=300\), the cubic coefficient reverses sign with increased screening (Table 1). At screening ratio 1, large negative superposition (\(c_3^K\approx-3.42\times10^4\)) and source (\(KX\approx-3.13\times10^4\)) terms overwhelm the positive correction energy (\(2.98\times10^4\)). At screening ratio 2, effective-radius mapping predicts \(+1.41\times10^3\), against about \(-3.8\times10^2\) from three-body mechanics. With the enlarged 195/150 trial family, endpoints remain negative at 2.5, bracket zero at 2.6, and turn strictly positive from 2.65 upward. At \(\kappa a=2.65\), where the pair coefficient lies in \([78.07955,78.07998]\), a computer-assisted evaluation in directed interval arithmetic gives the one-sided weak-problem bound \(c_{3,\mathrm{weak}}>2.9615\) (SI Sec. S8); it supplies no upper bound. Rescaling at constant \(Q\) gives \(c_{3,\mathrm{weak}}>3.174\) at an additional state with \(c_2=81.53538\), \(\kappa a\approx2.627\) and \(G\approx316.8\) (SI Sec. S4). Near the crossover, large terms nearly cancel: at \(\kappa a=2.5\), superposition and source sum to about −600 against a correction energy near +580.

\begin{table}[!htbp]
\small
\noindent \textbf{Table 1. Numerical endpoints of the cubic Brownian coefficient for screened-Coulomb spheres.} Mobility is constant and hydrodynamic interactions are omitted. The paths hold \(G=300\), fix \(Z\) through \((\kappa a,G)=(2.6,300)\), follow charge saturation through that state, or fix \(c_2=81.54\) (Figure 2). Mode counts denote the Ritz and upper trial families. At \(\kappa a=2.6\) the larger families give a narrower interval within the smaller families' interval. Cutoffs \(\rho_{\max}\) are in units of \(a\). Endpoints are rounded outward.

\smallskip
\noindent\begin{tabular}{@{}
  >{\raggedright\arraybackslash}p{(\linewidth - 14\tabcolsep) * \real{0.1238}}
  >{\raggedright\arraybackslash}p{(\linewidth - 14\tabcolsep) * \real{0.1238}}
  >{\raggedright\arraybackslash}p{(\linewidth - 14\tabcolsep) * \real{0.1238}}
  >{\raggedright\arraybackslash}p{(\linewidth - 14\tabcolsep) * \real{0.1238}}
  >{\raggedright\arraybackslash}p{(\linewidth - 14\tabcolsep) * \real{0.1238}}
  >{\raggedright\arraybackslash}p{(\linewidth - 14\tabcolsep) * \real{0.1238}}
  >{\raggedleft\arraybackslash}p{(\linewidth - 14\tabcolsep) * \real{0.1238}}
  >{\raggedleft\arraybackslash}p{(\linewidth - 14\tabcolsep) * \real{0.1238}}@{}}
\toprule
\begin{minipage}[b]{\linewidth}\raggedright
Path
\end{minipage} & \begin{minipage}[b]{\linewidth}\raggedright
\(\kappa a\)
\end{minipage} & \begin{minipage}[b]{\linewidth}\raggedright
\(G\)
\end{minipage} & \begin{minipage}[b]{\linewidth}\raggedright
Modes
\end{minipage} & \begin{minipage}[b]{\linewidth}\raggedright
\(\rho_{\max}\)
\end{minipage} & \begin{minipage}[b]{\linewidth}\raggedright
\(B\)
\end{minipage} & \begin{minipage}[b]{\linewidth}\raggedleft
\(c_3\) lower
\end{minipage} & \begin{minipage}[b]{\linewidth}\raggedleft
\(c_3\) upper
\end{minipage} \\
\midrule
Fixed \(G\) & 1 & 300.0 & 114 / 79 & 240, 960 & 3.383 & \(-35746\) & \(-35598\) \\
Fixed \(G\) & 2 & 300.0 & 195 / 150 & 240, 960 & 2.296 & \(-378.9\) & \(-376.4\) \\
Fixed \(G\) & 2.5 & 300.0 & 195 / 150 & 240, 960 & 2.061 & \(-22.78\) & \(-21.68\) \\
Fixed \(G\) & 2.6 & 300.0 & 195 / 150 & 240, 960 & 2.024 & \(-0.30\) & \(0.66\) \\
Fixed \(G\) & 2.65 & 300.0 & 195 / 150 & 240, 960 & 2.007 & \(8.37\) & \(9.28\) \\
Fixed \(G\) & 2.7 & 300.0 & 195 / 150 & 240, 960 & 1.990 & \(15.68\) & \(16.53\) \\
Fixed \(G\) & 2.75 & 300.0 & 195 / 150 & 240, 960 & 1.973 & \(21.82\) & \(22.63\) \\
Fixed \(Z\) & 2.4 & 336.3 & 114 / 79 & 240, 960 & 2.123 & \(-44.76\) & \(-40.61\) \\
Fixed \(Z\) & 2.5 & 317.4 & 114 / 79 & 240, 960 & 2.071 & \(-18.32\) & \(-14.88\) \\
Fixed \(Z\) & 2.65 & 291.8 & 114 / 79 & 240, 960 & 2.002 & \(6.09\) & \(8.75\) \\
Fixed \(Z\) & 2.75 & 276.5 & 114 / 79 & 240, 960 & 1.960 & \(15.84\) & \(18.12\) \\
Fixed \(Z\) & 3 & 243.0 & 114 / 79 & 240, 960 & 1.867 & \(27.69\) & \(29.28\) \\
Saturated \(Z\) & 2.5 & 302.8 & 114 / 79 & 240, 960 & 2.063 & \(-22.25\) & \(-18.92\) \\
Saturated \(Z\) & 2.65 & 298.7 & 114 / 79 & 240, 960 & 2.006 & \(7.85\) & \(10.56\) \\
Equal \(c_2\) & 2.2 & 134.8 & 114 / 79 & 240, 960 & 2.024 & \(-174.05\) & \(-171.40\) \\
Equal \(c_2\) & 2.4 & 201.0 & 114 / 79 & 240, 960 & 2.024 & \(-77.63\) & \(-74.88\) \\
Equal \(c_2\) & 2.6 & 300.0 & 114 / 79 & 240, 960 & 2.024 & \(-0.49\) & \(2.40\) \\
Equal \(c_2\) & 2.8 & 447.9 & 114 / 79 & 240, 960 & 2.024 & \(62.23\) & \(65.22\) \\
Equal \(c_2\) & 3 & 669.0 & 114 / 79 & 240, 960 & 2.024 & \(113.95\) & \(117.04\) \\
\bottomrule
\end{tabular}
\end{table}

Sensitivity tests around the \(G=300\) sign change show that discretization errors lie well below the sign margins. Varying quadrature orders, triangle and ray meshes, pair-grid resolution, weight cutoffs, and domain size one at a time at \(\kappa a=2.5\) and 2.65 shifts no endpoint by more than 0.02, against sign margins near 20 and 8 (SI Table S1). Re-evaluating the baseline optimal coefficients under refined quadrature shifts the correction energy by at most \(3.1\times10^{-3}\). Tightening the minimization eigenvalue cutoff drops near-null directions and raises the upper endpoint by up to 3.1, while expanding the trial family narrows both intervals without reversing either sign.

The sign reversal persists along physical charge paths and from 30 to \(3000\,k_BT\) in contact energy. Along the fixed-charge and saturated-charge paths, endpoints stay negative for \(\kappa a\le2.5\) and positive for \(\kappa a\ge2.65\) (Table 1). Over the contact-energy scan, the crossover bracket moves from \(3.45<\kappa a<3.6\) at \(G=30\) to \(1.5<\kappa a<1.8\) at \(G=3000\), where the narrower cutoff-sensitive end sits at 1.65 (SI Table S4). At the two tightest margins (0.09 at \(G=30\), \(\kappa a=3.6\); 0.15 at \(G=100\), \(\kappa a=3.05\)), mesh and domain refinements move endpoints by at most 0.005. At \(G=100\), raising the eigenvalue cutoff to \(10^{-10}\) admits zero inside the 114/79 interval, whereas the 195/150 family stays negative and a 50-digit re-solve confirms the assembled linear algebra (SI Sec. S4). We use the estimated crossing near \(\kappa a=2.6\) at \(G=300\) to fix \(Q_*\). Scaling predicts crossings at \(\kappa a=3.59\), 3.07, 2.10 and 1.67 at \(G=30\), 100, 1000 and 3000, inside every computed bracket. Along this curve, \(1+2\kappa aB\approx11.5\) throughout. The scan thus checks the numerical endpoints against an exact property of the model rather than testing a separate steepness rule.

\subsection{Comparison with structure-factor theory}\label{comparison-with-structure-factor-theory}

We tested the fluctuating-diffusion theory of \citet{ronis1986} at weak coupling and at colloidal interaction strengths (SI Sec. S3). In the dilute limit, Ronis's zero-shear integral reduces to one-dimensional quadratures of the potential, the Mayer function \(m=e^{-u}-1\), and its self-convolution. Tested against a weak Gaussian potential \(\epsilon\exp[-(\rho/2)^2]\), it matches our pair coefficient to \(5\times10^{-5}\) at amplitude \(\epsilon=0.01\). Its leading cubic term, \(-(9\sqrt{3}\pi/5)\epsilon^3\), agrees with the weak-coupling extrapolation of our three-body cluster calculation. At contact energy 300, however, free-diffusion relaxation and bare-potential stresses overestimate the pair coefficient by factors of 18 at screening 2 and 39 at 2.6, predicting cubic coefficients near \(-8\times10^4\) across the crossover (SI Table S3). We also evaluated the no-HI mode-coupling stress kernel of \citet[Eq. (40)]{banchio1999} with a single-exponential, de Gennes-narrowed relaxation of the structure factor, a simplified form of the relaxation used by \citet{verberg1997}, and the exact dilute structure factor. That closure recovers the hard-sphere mode-coupling pair value 36/25, yields 0.52--0.53 of the exact screened pair coefficient, and changes sign at fixed pair viscosity near \(\kappa a=2.3\) rather than 2.6, while remaining positive (74--80) across the \(G=300\) crossover. Finite-density cage-effect, integration-through-transients and dynamical density-functional closures \citep{felderhof2001, fuchs2005, tschopp2024} are not evaluated here.

\subsection{Inverse-power repulsion}\label{inverse-power-repulsion}

Soft inverse-power spheres \citep{heyes1994} undergo an analogous sign reversal between exponents \(n=12\) and 14, with interpolation placing the zero near \(n=12.3\) (Figure 3). By \(n=192\), the numerical interval encompasses the conditional hard-sphere ratio \(\mathcal R^{\mathrm{HS}}=0.4501\). Near the screened-Coulomb crossover, the effective-contact logarithmic slope is about 11.5, slightly below the inverse-power exponent at its zero. At matched steepness, however, screened-Coulomb ratios \(\mathcal R=c_3/c_2^{8/5}\) lie systematically above inverse-power values, showing that a single local contact slope does not collapse distinct soft-potential families onto one curve.

\begin{figure}[tbp]
\centering
\includegraphics[width=0.88\linewidth]{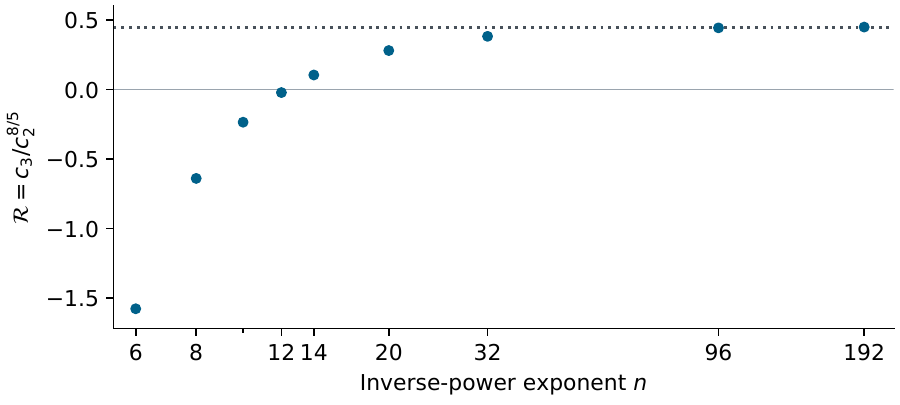}
\caption{Normalized cubic Brownian coefficient $\mathcal R=c_3/c_2^{8/5}$ for inverse-power spheres $u=(2/\rho)^n$ versus exponent $n$ (logarithmic scale). Vertical bars mark numerical endpoints (195/150 family at $\rho_{\max}=240$ for $n\le32$, with 960 at $n=8$; 114/79 family at $\rho_{\max}=120$ for $n=96$ and 192). The dotted line denotes the conditional hard-sphere reference $\mathcal R^{\mathrm{HS}}=0.4501$.}
\label{fig:inverse}
\end{figure}

\subsection{Brownian-dynamics checks}\label{brownian-dynamics-checks}

We simulated three states in the negative regime using constant-mobility Brownian dynamics \citep{ermak1978}. For the Green--Kubo stress correlation \citep{heyesmitchell1994, foss2000, lin2017}, our local estimator correlates each pair virial with those of neighbors within a fixed radius (SI Sec. S5). Total uncertainties combine statistical error in quadrature with analysis-variant shifts, and fits enforce the pair intercept of the truncated simulation force law to within \(2\times10^{-4}\). For inverse-power \(n=8\), simulations yield \(c_3=-3.54\pm0.09\) (statistical; total error 0.25, or 0.40 across all variants). Full-potential variational endpoints \([-3.6548,-3.6513]\) lie 0.43 total errors away, while truncating the variational force at the simulation cutoff shifts them by +0.234 to −3.42, within 0.50 total errors of the simulation estimate. Notably, \(c_3\) is roughly twenty times more sensitive to force truncation than \(c_2\), and the extracted estimate varies with the fitted concentration window. At screened-Coulomb \((\kappa a,G)=(1,300)\), where force-cutoff shifts are under one-tenth of the uncertainties, Green--Kubo dynamics give \(c_3'=-1.92\pm0.28\), lying half an error from the variational interval \([-2.084,-2.075]\) (−1.69±0.30 under the alternative fit form).

At \((\kappa a,G)=(2,300)\), pooling 32 trajectories with a local stress-correlation cutoff of \(10b_\eta\) gives \(c_3'=-0.776\pm0.158\) (total error). That value is negative at the three-error threshold for this cutoff, yet lies 1.8 total errors below the variational range \([-0.4909,-0.4876]\). Extending the local correlation cutoff to \(12b_\eta\) gives \(-0.655\pm0.427\), leaving the sign unresolved. Paired cutoff extensions from \(12b_\eta\) to \(16b_\eta\) shift the estimate further to \(-0.522\pm0.437\), or near zero when a quadratic paired shift is fitted. Dynamic simulations at larger correlation cutoffs therefore leave the sign at \(\kappa a=2\) and the residual cutoff bias open, and additional simulations across four states spanning the crossover carry uncertainties too large to decide the sign (SI Sec. S8).

\section{Far-field hydrodynamic interactions}\label{far-field-hydrodynamic-interactions}

To assess how far-field solvent coupling modifies the constant-mobility picture, we introduce Rotne--Prager--Yamakawa (RPY) pair mobilities alongside affine shear advection \citep{rotne1969, yamakawa1970}. At contact energy 300, adding RPY mobility increases the pair coefficient by 14.9\% at screening ratio 1 and shifts the 76-mode Ritz cubic estimate by \(+1.19\times10^3\) (about 3.3\% of the no-HI magnitude). Relative shifts grow larger near the crossover: +165 (44\% of the no-HI magnitude) at screening 2, and +56 (exceeding the no-HI value near +40) at screening 3. The resulting indicative coefficients stay negative at screening 2 and positive at 3, as superposition, source, and energy terms respond asymmetrically to hydrodynamic mobility (SI Sec. S6).

These RPY shifts are finite-domain differences evaluated within the 76-mode family and added to no-HI Ritz values without an upper endpoint. The potential cutoffs keep only separations above \(2\lambda\), so the overlap form of the RPY tensor is never used (SI Sec. S6). Full hydrodynamic treatments of suspension viscosity and accelerated Stokesian dynamics also include particle stresslets, near-field lubrication, and non-affine hydrodynamic drift \citep{batchelor1972, cichocki1988, ladd1990, thomas1991, wagner1993, wagner1994, wajnryb1997, banchio2003}. The steep-shell control probes small ratios of hydrodynamic radius to shell radius. At \(\kappa a=2\) and \(\lambda=1\), the hydrodynamic radius is about \(0.44b_\eta\), so the shift is indicative rather than converged. Moreover, the high-frequency hard-sphere viscosity coefficient of \(9.09\pm0.02\) from three-body HI \citep[Eqs. (105)--(106)]{cichocki2003} represents a distinct instantaneous hydrodynamic stress studied for Yukawa colloids \citep{heinen2011} and for soft and permeable particles \citep{riest2015}. Determining the exact crossover location with full HI remains an open problem.

\section{Implications for dilution measurements}\label{implications-for-dilution-measurements}

An experimentally measured cubic viscosity coefficient differs from the fixed-parameter value whenever interaction parameters \(\theta=(\kappa a,G)\) drift with particle concentration along a dilution path. Expanding \(\theta(\phi)=\theta_0+\phi\,\theta_1+O(\phi^2)\) introduces a linear-drift correction at cubic order:
\begin{equation}
c_{3,\mathrm{app}}=c_3(\theta_0)+\nabla_\theta c_2(\theta_0)\cdot\theta_1 ,
\end{equation}
alongside analogous expansions of any additional stress contributions. At fixed added salt, released counterions raise screening with concentration \citep[Sec. 4]{russel1978}. Deionized latex suspensions show a maximum or plateau of the reduced viscosity at low concentration \citep{yamanaka1993}. Isoionic dilution instead holds the total ionic strength fixed \citep{chan1966}, and dilution with a solvent of fixed ionic strength holds only the added salt fixed \citep{imhof1994}. For \(G=300\) and \(\ell_B/a=0.036\) at fixed effective charge, this ionic drift term equals roughly 1.5 times the no-HI cubic coefficient at \(\kappa a=1\), and reaches \(-1.0\times10^3\) to \(-7\times10^2\) across \(\kappa a=2.5\)--2.75, overwhelming the computed \(|c_3|\le23\). Mixing a dialyzed stock with its own serum suppresses the ionic drift to 0.055 times the cubic term at \(\kappa a=1\) under ideal monovalent Donnan balance. Near the crossover, however, the residual drift near −40 still masks the intrinsic three-body term (SI Sec. S7). Experiments should therefore target states well away from the crossover, where screened repulsion and effective hard-sphere mapping predict widely separated cubic coefficients under independent salt and charge control. In very dilute silica suspensions, specific viscosity rose linearly without detectable secondary electroviscous curvature \citep{skvarla2023}, while at low salt, nonlinear electrostatics and counterion-mediated three-body forces \citep{russ2002, brunner2004, dobnikar2004}, or constant-potential surfaces in a nonpolar solvent \citep{merrill2009}, can add intrinsic many-body interactions.

Statistical precision places a second constraint on viscometric measurements. At \(\kappa a=1\), \(G=300\) without HI, Brownian dynamics estimates a scaled quartic coefficient \(c_4'=7.2\pm1.0\). Consider eight equally spaced concentrations up to scaled volume fraction 0.1 with independent equal noise. Achieving a 10\% statistical uncertainty on the cubic coefficient requires an absolute viscosity-ratio noise near \(5\times10^{-6}\) when the quartic term is known, or \(6\times10^{-7}\) when it is co-fitted. Even the uncertainty of the simulated quartic term transfers a 10\% systematic uncertainty onto \(c_3\). High-throughput automated capillary and multiplexed microfluidic viscometers expand accessible concentration sampling \citep{grupi2012, solomon2014}, though serum-matched dilution precision at the \(10^{-6}\) level remains an open experimental frontier.

\section{Discussion}\label{discussion}

These three-body calculations demonstrate that matching the pair viscosity of screened-repulsive spheres does not determine the next cubic concentration coefficient. States sharing \(c_2=81.54\) (\(B=2.024\)) span cubic Brownian coefficients from −173 to +115 as \(\kappa a\) increases, whereas effective hard-sphere mapping assigns +515 to every state. In the pair-adjoint decomposition, the correction energy \(KD\) stays anchored within 1.2\% across the matched family, while the interaction shape acts through the pair-superposition and third-body source terms. Ronis's structure-factor theory agrees with the three-body result for a weak test potential, and the inverse-power endpoints approach the conditional hard-sphere value at the steepest exponent; the three-particle calculation connects these limits through a sign reversal. The observed sign change follows a curve of constant \(Q\) in the screened-Coulomb family. The common effective-contact slope along this curve follows from the scaling symmetry. A computer-assisted bound certifies the positive sign at one state of the matched family. Microstructural closures \citep{lionberger1997jcp, nazockdast2012, tschopp2024} and effective hard-sphere descriptions of charged dispersions \citep{russel2009} thus gain a numerical benchmark: equal-pair-viscosity states with opposite cubic signs in the constant-mobility model.

Three clear boundaries define the scope of these quantitative claims without altering the qualitative sign contrast. First, relating the weak-problem endpoints to the physical Smoluchowski coefficient remains conditional on the weak-solution and remote-remainder hypotheses (H1)--(H4), carried over from the hard-sphere benchmark. Second, the tabulated intervals are numerical evaluations of continuum inequalities lacking rigorous bounds on omitted tails and discretization. Discretization shifts stay far below the sign margins at \(G=300\) and at the narrowest scan brackets. However, raising the minimization eigenvalue cutoff admits zero in the 114/79 interval at \(G=100\), \(\kappa a=3.05\) (where the 195/150 family stays negative at \([-0.9921,-0.2081]\)) and forces the wider bracket \(1.5<\kappa a<1.8\) at \(G=3000\). Third, while Green--Kubo simulations corroborate the negative variational endpoints at \(n=8\) and \(\kappa a=1\), residual cutoff bias at \(\kappa a=2\) and statistical noise near the crossover leave direct dynamic resolution on the positive side open.

We deliberately isolate the role of potential softness by holding particle mobility constant, and both far-field hydrodynamic shifts and concentration-dependent ionic strength grow comparable to or larger than \(c_3\) right at the crossover. The sign reversal persists along fixed-charge and saturated-charge paths as well as fixed contact energy, showing that it is not an artifact of parameterizing at constant surface potential. At the same time, ionic dilution terms dominate the measured curvature near the zero-crossing, so experimental tests aimed at separating screened three-body physics from effective hard-sphere mapping should probe strongly or weakly screened regimes far from the crossover.

\section{Conclusion}\label{conclusion}

Matching the pair viscosity of charge-stabilized spheres with an effective hard-sphere radius predicts a positive cubic concentration coefficient. Solving the constant-mobility three-particle problem for screened-Coulomb spheres instead yields cubic coefficients spanning from −173 to +115 across states sharing the same pair viscosity (\(B=2.024\)), all far below the mapped hard-sphere value of 515. At \(G=300\) the coefficient reverses sign between \(\kappa a=2.5\) and 2.65, and this sign reversal persists along fixed and saturated effective-charge paths as well as across contact energies from 30 to \(3000\,k_BT\). A computer-assisted bound establishes a positive weak coefficient at an additional matched state. The tabulated endpoints are numerical estimates. Identifying the weak coefficient with the physical coefficient requires the weak-solution and remote-boundary hypotheses. At the two more weakly screened matched states, \(\kappa a=2.2\) and 2.4, the calculated cubic coefficient is negative while the hard-sphere prediction is positive.

\section*{Declarations}\label{declarations}
\addcontentsline{toc}{section}{Declarations}

\textbf{Author contributions.} Julian Olszewski: Conceptualization, methodology, formal analysis, investigation, funding acquisition, and review and editing. Zijian Liu: Methodology, formal analysis, investigation, and review and editing. Jie Xu: Software, supervision, writing of the original draft, and review and editing.

\textbf{Funding.} J. Olszewski acknowledges support from the University of Illinois Chicago Chancellor's Undergraduate Research Award.

\textbf{Conflicts of interest.} The authors have no conflicts to disclose.

\textbf{Data availability.} The code and data that support the findings of this study will be openly available in the University of Illinois Chicago repository INDIGO upon publication (\url{https://doi.org/10.25417/uic.35306263}).

\section*{Declaration of generative AI and AI-assisted technologies in the manuscript preparation process}\label{declaration-of-generative-ai-and-ai-assisted-technologies-in-the-manuscript-preparation-process}
\addcontentsline{toc}{section}{Declaration of generative AI and AI-assisted technologies in the manuscript preparation process}

The authors used Claude Opus 5.5 and Fable 5.2 (Anthropic, through Claude Code) and GPT-6.2 (OpenAI, through Codex) to assist with literature verification. Gemini 4 Neon (Google) and GPT-6.3 (OpenAI, through Codex) assisted with editing the manuscript under the authors' direction. The authors are responsible for the accuracy, originality and final content of this work.

\bibliographystyle{elsarticle-harv}
\bibliography{refs}

\clearpage
\begin{center}{\Large Supporting Information}\end{center}
\setcounter{section}{0}\setcounter{equation}{0}\setcounter{figure}{0}
\renewcommand{\thesection}{S\arabic{section}}
\renewcommand{\theequation}{S\arabic{equation}}
\renewcommand{\theHsection}{S\arabic{section}}
\renewcommand{\theHequation}{S\arabic{equation}}
\textbf{Contents.} Sec. S1: Three-body problem, cluster integrals and trial space · Sec. S2: Relaxation and numerical controls (Tables S1--S2) · Sec. S3: Structure-factor theory (Table S3) · Sec. S4: Additional states, scaling and contact-energy scan (Table S4) · Sec. S5: Brownian dynamics (Table S5) · Sec. S6: Mobility checks (Table S6) · Sec. S7: Dilution estimates (Table S7) · Sec. S8: Additional dynamic evidence and the positive weak-problem certificate · References.

\section{Three-body problem, cluster integrals and trial space}\label{three-body-problem-cluster-integrals-and-trial-space}

\subsection{Pair problem}\label{pair-problem}

We use units \(a=D_0=k_BT=1\). Let \(w=e^{-u}\), \(m=w-1\) the Mayer function, \(\boldsymbol n_{ij}\) the unit separation vector and \(N_{ij}=\boldsymbol n_{ij}\boldsymbol n_{ij}^{\mathsf T}-I/3\). To first order in the Péclet number the pair distribution is \(g_2=w(\rho)[1+\mathrm{Pe}\,f(\rho)\,n_xn_y]\), and the radial pair response \(f\) solves
\begin{equation}
(2g_\parallel\rho^2 w f')'-12g_\perp w f=-w u'\rho^3,\qquad
c_2=\frac{9}{20}\int_0^\infty w u'f\rho^3\,d\rho .
\end{equation}
For constant mobility \(g_\parallel=g_\perp=1\). The affine source of pair \(ij\) in this convention is \(S_{ij}=\rho_{ij}u'(\rho_{ij})N_{ij}\), so that the pair operator \(2\nabla\cdot(w\nabla)\) applied to \(fN\) plus \(wS\) vanishes. The model is fully soft. The solver works on a logarithmic grid of 200000 points between the separation where \(u=60\), at which it imposes \(f'=0\), and \(\rho=400\), at which it imposes \(\rho f'+3f=0\) and beyond which it continues \(f\) as \(\rho^{-3}\). Changing the grid to 400000 points changes \(c_2\) by less than \(10^{-9}\) relative and the cubic coefficient by less than \(10^{-6}\) (Table S1). At hydrodynamic radius \(\lambda a\) and \(\rho\ge2\lambda\), the RPY mobilities are \(g_\parallel=1-3\lambda/(2\rho)+\lambda^3/\rho^3\) and \(g_\perp=1-3\lambda/(4\rho)-\lambda^3/(2\rho^3)\).

\subsection{Measure, cluster integrals and source}\label{measure-cluster-integrals-and-source}

For three particles with side lengths \(r=\rho_{12}\), \(s=\rho_{13}\) and \(q=\rho_{23}\) the triangle domain is \(r,s>0\), \(|r-s|<q<r+s\). After translation is removed, the configuration volume element is \(8\pi^2rsq\,dr\,ds\,dq\) times the orientation measure, and orientation averaging of the \(xy\) components of covariant symmetric traceless tensors \(A\) and \(B\) gives \(A\!:\!B/10\). The pairing used throughout is therefore
\begin{equation}
\langle A,B\rangle=\frac{8\pi^2}{10}\int_0^\infty\!\!\int_0^\infty\!\!\int_{|r-s|}^{r+s}rsq\,(A\!:\!B)\,dq\,ds\,dr ,
\end{equation}
so that \(X=\langle f_3^K,E\rangle\), \(D=\langle\chi,E\rangle\) and \(\mathcal E(F,V)=\langle\sum_iW\nabla_iF,\nabla_iV\rangle\), with the superposition field \(f_3^K=\sum_{i<j}f(\rho_{ij})N_{ij}\). Integrals over ordered sides carry the permutation factor 6.

The superposition coefficient uses the self-convolution of the Mayer function,
\begin{equation}
H(r)=\int m(|\boldsymbol s|)\,m(|\boldsymbol s-\boldsymbol r|)\,d^3s=\frac{2\pi}{r}\int_0^\infty s\,m(s)\int_{|r-s|}^{r+s}q\,m(q)\,dq\,ds .
\end{equation}
With
\begin{equation}
\begin{aligned}
A_1&=\frac{4\pi}{15}\int_0^\infty r^3u'wfH\,dr,\\
A_2&=\frac{8\pi^2}{10}\int_0^\infty\!\!\int_0^\infty r^2s\,u'(r)w(r)w(s)f(s)
\int_{|r-s|}^{r+s}q\,m(q)\left[\Big(\frac{r^2+s^2-q^2}{2rs}\Big)^2-\frac13\right]dq\,ds\,dr ,
\end{aligned}
\end{equation}
the direct cluster expression and its convolution form are
\begin{equation}
c_3^K=\frac{81}{64\pi^2}(A_1+2A_2)=\frac{27}{80\pi}\int_0^\infty (r^3f)'\,w\,H\,dr .
\end{equation}
The two forms are evaluated independently, and at \(G=300\) and \(\kappa a=2.5\), 2.6 and 2.65 they agree to \(3\times10^{-10}\) relative. The integrations by parts behind the convolution form have no boundary terms in the soft model: \(w\) vanishes faster than any power of \(\rho\) as \(\rho\to0\), \(\rho^3f\) tends to a constant at large \(\rho\), and \(m\) and \(H\) decay exponentially for screened repulsion.

Let \(U_3=\sum_{i<j}u(\rho_{ij})\), \(W=e^{-U_3}\), \(\mathcal L=\sum_i\nabla_i\cdot(W\nabla_i)\) and \(F_{ij}=f(\rho_{ij})N_{ij}\). The residual source of the correction is
\begin{equation}
E=\mathcal Lf_3^K+W\sum_{i<j}S_{ij}=-W\sum_{i<j}\sum_{p\in\{i,j\}}\big(\nabla_pU_3-\nabla_pu(\rho_{ij})\big)\cdot\nabla_pF_{ij} ,
\end{equation}
where the contraction acts on the spatial derivative index. Each term isolates the force of the third particle on the response of pair \(ij\), and \(E\) vanishes when the third particle is removed. The implementation differentiates \(f\boldsymbol n\boldsymbol n^{\mathsf T}\) in place of \(fN\); the two differ by a multiple of the identity, which every traceless contraction removes. The source was compared with central finite differences (step \(2\times10^{-4}\)) at six screened-Coulomb triples (\(G=300\), \(\kappa a=2\)) and six \(n=24\) triples drawn with a fixed seed. The traceless Frobenius norm of the difference is at most \(6.5\times10^{-7}\); relative to the norm of the source it is \(1.2\times10^{-7}\) to \(6.0\times10^{-6}\) wherever that norm exceeds 0.09. At triples where the source nearly vanishes (\(\lVert E\rVert\le3\times10^{-5}\)) the relative difference reaches 0.61 at an absolute difference of \(1.7\times10^{-8}\), the cancellation level of the second differences. With HI we replace \(\mathcal L\) by \(\sum_{ij}\nabla_i\cdot(WM_{ij}\nabla_j)\) and subtract the isolated pair operators before evaluating the source. At third-sphere separations 60, 150 and 400 the sampled residual magnitudes are \(4.5\times10^{-6}\), \(5\times10^{-8}\) and \(3\times10^{-10}\).

\subsection{Trial space}\label{trial-space}

For a noncollinear triangle the reflection-even, rotation-covariant symmetric traceless tensor lies in the span of \(N_{12},N_{13},N_{23}\). Reflection through the triangle plane leaves the configuration unchanged and eliminates the mixed normal and in-plane entries, the three dyads span the remaining three-dimensional space, and permutation symmetry relates the three coefficient functions. We use
\begin{equation}
F=\sum_{i<j}N_{ij}g(\rho_{ij};\rho_{ik},\rho_{jk}),\qquad
g=z_{ij}^{p}(z_{ik}^{q}z_{jk}^{r}+z_{ik}^{r}z_{jk}^{q}),\quad
z_{ij}=2B/\rho_{ij}.
\end{equation}
Total degree at least 3 makes the energy integrable when all three separations grow together. When one particle recedes from a fixed pair, a mode with pair sum \(m\) gives an energy contribution proportional to \(\int^\infty \rho^{2-2m}\,d\rho\), so every pair sum must exceed \(3/2\) in the Ritz family, and integer exponents give a minimum pair sum of 2. A family contains every integer triple \((p,q,r)\) with \(q\le r\), every pair sum at least 2 and total degree from 3 to a maximum of 10 or 12, which gives 114 or 195 Ritz modes; the smaller family is a subset of the larger one. Families that also contain modes with pair sum 1 give \(KD\) within 0.011\% in ten cases, with the same signs. Half-integer exponents, slower tails and shifted radial powers were tested at \(n=8\); the integer and half-integer values differ by less than 0.001 in \(KD\).

\section{Relaxation and numerical controls}\label{relaxation-and-numerical-controls}

\subsection{Residual and ray form}\label{residual-and-ray-form}

For the finite-energy weak solution \(\chi\), the Riesz identity gives
\begin{equation}
D=2\ell(v)-\mathcal E(v,v)+\|r_v\|_*^2,\qquad
\|r_v\|_*^2=\sup_{F\ne0}\frac{|r_v(F)|^2}{\mathcal E(F,F)} .
\end{equation}
The hard-sphere derivation of \citet{olszewski2026} (SI Sec. S2.4) projects the gradient onto dilation and rotation. The orthonormal Jacobi pair \(Y\) satisfies \(R^2=3|Y|^2\). The rotation directions about the principal axes diagonalize the configuration inertia form and are perpendicular to dilation, and each generator has squared configuration length at most \(|Y|^2\). Covariance gives \([L_j,F]\) along the generator \(L_j\), with \(\sum_j|[L_j,F]|^2=6|F|^2\); a rotation that leaves a collinear configuration unchanged gives a zero derivative by covariance. The factors 3 and 18 follow from the scale conversion, and multiplication by the positive soft equilibrium weight gives the relaxed energy. Its continuum use requires extension to the weighted energy space.

We use the volume residual \(E+\nabla\cdot(W\nabla v)\) on smooth compactly supported tests; use on the full energy space requires the corresponding decay and continuity. At given shape the sorted distances are \((s,ps,(p+t)s)\) with \(p\ge1\) and \(0\le t\le1\). With \(L^2=1+p^2+(p+t)^2\), we have \(R=sL\), and the relative volume measure is proportional to \(p(p+t)s^5\,ds\,dp\,dt\). The relaxed energy density before weighting by \(W\) is \((3/L^2)(|\partial_sF|^2+6|F|^2/s^2)\). Each tensor component gives a weighted scalar problem along \(s\). Cauchy--Schwarz over the shapes bounds the squared norm by \(N(d)=q_0+2q^{\mathsf T}d+d^{\mathsf T}Qd\) for trial coefficients \(d\). With Ritz matrix \(\boldsymbol A\) and source vector \(\boldsymbol\ell\), the resulting upper functional is
\begin{equation}
2\boldsymbol\ell^{\mathsf T}d-d^{\mathsf T}\boldsymbol Ad+N(d).
\end{equation}
This is a continuum upper inequality for trial fields with finite relaxed norm on the full domain. The numerical calculation minimizes the discrete quadratic form with unit-diagonal Gram scaling and eigenvalue cutoff \(10^{-12}\).

\subsection{Cutoffs, tails and assembly}\label{cutoffs-tails-and-assembly}

The quadrature caps the largest side \(\rho_{\max}\) in units of \(a\) and excludes \(W<\exp(-32.2)\). These cutoffs differ from the Jacobi coordinate \(R\) and from the force and stress-correlation cutoffs of the dynamics. The implementation integrates the volume residual on the retained domain. A finite ray supremum can be below its continuum counterpart, and a finite domain with a volume load and natural ray boundary condition does not itself certify the continuum residual or bound its omitted tails.

In the 114-mode Ritz family, 35 modes with minimum pair sum 2 have relaxed matrix diagonals that grow approximately linearly with the cutoff, and the unrestricted minimizer puts 90\% of its energy on these modes. At fixed coefficients, increasing the cutoff raises the upper functional by up to 1.4 in \(KD\) in the large-cutoff comparisons. The upper family therefore requires every pair sum to be at least 3, which leaves 79 of 114 or 150 of 195 modes. Single-mode and fixed-coefficient tests support numerical stability for these families. Full-domain finiteness of their relaxed norms remains a condition of the upper inequality.

For \(\kappa a=2\) with 79 upper modes, the piecewise-linear \(KD_{\rm up}\) at maximum sides 120, 240, 480, 960, 1920 and 3840 is approximately 1371.35, 1371.47, 1371.51, 1371.49, 1371.46 and 1371.44; the spread from 240 onward is about 0.07. At \(\kappa a=1\), the computed upper \(c_3\) differs by about 0.88 between 240 and 960. The endpoint rule, specified before the effective-charge and equal-pair-viscosity states were computed, adds 0.05 to the largest upper value over the computed cutoffs and subtracts from the Ritz value at the largest cutoff its decrease from the next cutoff when it decreased. The inverse-power upper allowance is 0.001. The allowances do not bound the continuum errors. Near the zero the endpoints are small differences of large terms: at \(\kappa a=2.5\), \(c_3^K\approx-309\), \(KX\approx-292\) and \(KD\approx578\), and at \(\kappa a=2.75\) the three terms are about −199, −189 and 410 (Ritz values of the 195/150 family).

A pointwise test of the relaxation inequality with jets of rank 20 at 900 configurations detects increases of the radial or angular constants. The integrated test in the 114-mode span at \(\kappa a=2\) gives minimum generalized eigenvalue 1.016 and fails when the radial constant increases by about 1.6\%. Five manufactured corrections give relaxed norms above the known errors at the sampled coefficients; those tests still pass with constants increased by 15\%, so they detect only large errors. The manufactured ray solution with consistent endpoint conditions gives relative errors \(4.8\times10^{-3}\), \(1.3\times10^{-3}\) and \(3.5\times10^{-4}\) on successive refinements.

\subsection{Numerical sensitivity at the states that bound the sign change}\label{numerical-sensitivity-at-the-states-that-bound-the-sign-change}

At \(G=300\) the samples \(\kappa a=2.5\) and 2.65 decide the sign change, so each numerical setting was changed there one at a time (Table S1). For the correction energy the base setting uses the 114/79 family at \(\rho_{\max}=240\). Each variant was re-optimized on its own matrices; separately, the base optimal coefficients were evaluated on the variant's matrices, which isolates the quadrature error of the functionals from the choice of optimum. The superposition coefficient and \(X\) were refined independently: raising the radial Gauss order from 6 to 10 with halved panels, or doubling the pair grid, changes \(c_3^K\) by less than \(10^{-6}\), and raising the shape and ray orders of \(X\) from 3 to 5 and from 4 to 6 changes \(KX\) by \(+6.7\times10^{-4}\) and \(+5.8\times10^{-4}\) at the two states; halving all meshes after that changes it by less than \(10^{-8}\). The eigenvalue cutoff of the minimization changes the retained subspace rather than the quadrature. In exact arithmetic every retained subspace gives valid continuum inequalities, so the cutoff rows measure the dependence on that choice, not an error.

\begin{table}[!htbp]
\small
\noindent \textbf{Table S1. Changes of the numerical endpoints of \(c_3\) under one-at-a-time changes of the numerical settings.} \(G=300\), constant mobility. Re-optimized: endpoint change after minimizing on the variant's matrices. Fixed vector: change of \(KD\) when the base optimal coefficients are evaluated with the variant's quadrature (Ritz / upper).

\smallskip
\noindent\begin{tabular}{@{}
  >{\raggedright\arraybackslash}p{(\linewidth - 8\tabcolsep) * \real{0.1980}}
  >{\raggedright\arraybackslash}p{(\linewidth - 8\tabcolsep) * \real{0.1980}}
  >{\raggedleft\arraybackslash}p{(\linewidth - 8\tabcolsep) * \real{0.1980}}
  >{\raggedleft\arraybackslash}p{(\linewidth - 8\tabcolsep) * \real{0.1980}}
  >{\raggedright\arraybackslash}p{(\linewidth - 8\tabcolsep) * \real{0.1980}}@{}}
\toprule
\begin{minipage}[b]{\linewidth}\raggedright
\(\kappa a\)
\end{minipage} & \begin{minipage}[b]{\linewidth}\raggedright
Setting changed
\end{minipage} & \begin{minipage}[b]{\linewidth}\raggedleft
Lower
\end{minipage} & \begin{minipage}[b]{\linewidth}\raggedleft
Upper
\end{minipage} & \begin{minipage}[b]{\linewidth}\raggedright
Fixed vector (\(10^{-3}\))
\end{minipage} \\
\midrule
2.5 & Gauss orders 5/5/6 & \(0\) & \(+0.0023\) & \(-0.65\) / \(+1.66\) \\
2.5 & shape mesh halved & \(0\) & \(+0.0004\) & \(-0.64\) / \(-0.30\) \\
2.5 & ray mesh halved & \(0\) & \(+0.0030\) & \(0\) / \(+3.06\) \\
2.5 & weight cutoff \(e^{-40}\) & \(0\) & \(-0.0007\) & \(0\) / \(-0.70\) \\
2.5 & pair grid doubled & \(0\) & \(0\) & \(0\) / \(0\) \\
2.5 & \(\rho_{\max}=1920\) & \(-0.0185\) & \(-0.0121\) & \\
2.5 & eigenvalue cut \(10^{-10}\) & \(-0.6468\) & \(+3.0558\) & \\
2.5 & eigenvalue cut \(10^{-14}\) & \(+0.0631\) & \(-0.6103\) & \\
2.5 & trial family 195/150 & \(+0.1934\) & \(-2.0004\) & \\
2.65 & Gauss orders 5/5/6 & \(0\) & \(+0.0014\) & \(-0.57\) / \(+0.90\) \\
2.65 & shape mesh halved & \(0\) & \(-0.0001\) & \(-0.56\) / \(-0.65\) \\
2.65 & ray mesh halved & \(0\) & \(+0.0024\) & \(0\) / \(+2.44\) \\
2.65 & weight cutoff \(e^{-40}\) & \(0\) & \(-0.0006\) & \(0\) / \(-0.55\) \\
2.65 & pair grid doubled & \(0\) & \(0\) & \(0\) / \(0\) \\
2.65 & \(\rho_{\max}=1920\) & \(-0.0149\) & \(-0.0113\) & \\
2.65 & eigenvalue cut \(10^{-10}\) & \(-0.5215\) & \(+2.4497\) & \\
2.65 & eigenvalue cut \(10^{-14}\) & \(+0.0533\) & \(-0.4776\) & \\
2.65 & trial family 195/150 & \(+0.1636\) & \(-1.6390\) & \\
\bottomrule
\end{tabular}
\end{table}

\subsection{Alternate discretization}\label{alternate-discretization}

The alternate code uses sorted sides \((x_1+x_2,x_1+x_3,x_2+x_3)\) with \(0\le x_1\le x_2\le x_3\), \(x_3\) as the ray variable, fourth-order finite differences and degree-five continuous elements. It shares the pair response, source, trial modes and the placement of the triangle in space, so it mainly tests the ray assembly. On a coarser shape grid the two implementations differ by about −0.019 in both endpoints; the grid of Table S2 removes this difference. At \(\kappa a=2\) with 79 upper modes and \(\rho_{\max}=240\) the alternate code gives \(KD_{\rm up}=1371.482\), within 0.010 of the piecewise-linear result and within the pre-specified tolerance of 0.10; the piecewise-linear supremum is smaller at matched settings. The comparison at \(\kappa a=2.75\) uses the same tolerance of 0.10, and those at \(\kappa a=1\), 2.5, 2.6 and \(n=8\) use 2\% of the numerical width. The \(\kappa a=1\) difference exceeds 0.10 and passes its width-relative criterion; there the alternate endpoint at \(\rho_{\max}=240\) lies below the piecewise-linear endpoint at 960 that Table 1 uses. At \(\kappa a=2.65\) a matched comparison with 79 upper modes at \(\rho_{\max}=240\) (2304 rays, 389552 points) gives \(KD_{\rm up}=470.0282\) against the piecewise-linear 470.0256, a difference of +0.003; at 2.6 and 2.75 the differences are +0.003 and +0.002. No matched high-order check exists at 960 for \(\kappa a=1\) or for the 150-mode rows.

\begin{table}[!htbp]
\small
\noindent \textbf{Table S2. Matched numerical upper estimates of the correction energy.} Values are \(KD_{\rm up}\) with 79 upper modes. The last column gives alternate minus piecewise-linear.

\smallskip
\noindent\begin{tabular}{@{}
  >{\raggedright\arraybackslash}p{(\linewidth - 8\tabcolsep) * \real{0.1980}}
  >{\raggedright\arraybackslash}p{(\linewidth - 8\tabcolsep) * \real{0.1980}}
  >{\raggedright\arraybackslash}p{(\linewidth - 8\tabcolsep) * \real{0.1980}}
  >{\raggedright\arraybackslash}p{(\linewidth - 8\tabcolsep) * \real{0.1980}}
  >{\raggedright\arraybackslash}p{(\linewidth - 8\tabcolsep) * \real{0.1980}}@{}}
\toprule
\begin{minipage}[b]{\linewidth}\raggedright
\(\kappa a\) or \(n\)
\end{minipage} & \begin{minipage}[b]{\linewidth}\raggedright
\(\rho_{\max}\)
\end{minipage} & \begin{minipage}[b]{\linewidth}\raggedright
Piecewise-linear
\end{minipage} & \begin{minipage}[b]{\linewidth}\raggedright
Alternate
\end{minipage} & \begin{minipage}[b]{\linewidth}\raggedright
Difference
\end{minipage} \\
\midrule
2 & 240 & 1371.472 & 1371.482 & +0.010 \\
2 & 960 & 1371.490 & 1371.499 & +0.009 \\
1 & 240 & 29949.356 & 29949.595 & +0.240 \\
2.5 & 240 & 581.240 & 581.244 & +0.004 \\
2.6 & 240 & 503.542 & 503.545 & +0.003 \\
2.75 & 240 & 411.732 & 411.734 & +0.002 \\
\(n=8\) & 240 & 2.406027 & 2.406038 & +0.000011 \\
\bottomrule
\end{tabular}
\end{table}

The same alternate ray scheme was applied at the two end members of the equal-pair-viscosity family, \(\kappa a=2.2\) and 3, with the 79 modes of pair sum at least 3 at \(\rho_{\max}=240\) and 960 (383,112 to 563,800 ray nodes). There the superposition coefficient was recomputed from the direct cluster integral and checked against the convolution form, and \(KX\) was re-integrated on separate triangle and radial nodes. These static re-evaluations move \(c_3^K+KX\) by at most \(6.4\times10^{-4}\). The table below compares the two assemblies at the base eigenvalue cutoff \(10^{-12}\), with endpoints rounded outward. Both endpoints use the 79-mode family without the endpoint allowance, so the lower values lie below the 114-mode values of main Table 1. The alternate assembly moves no endpoint by more than 0.0047. The last two columns vary the spectral cutoff in the alternate assembly while retaining the original static terms. Both signs persist.

\begin{center}
\small
\begin{tabular}{@{}
  >{\raggedright\arraybackslash}p{(\linewidth - 10\tabcolsep) * \real{0.1650}}
  >{\raggedright\arraybackslash}p{(\linewidth - 10\tabcolsep) * \real{0.1650}}
  >{\raggedright\arraybackslash}p{(\linewidth - 10\tabcolsep) * \real{0.1650}}
  >{\raggedright\arraybackslash}p{(\linewidth - 10\tabcolsep) * \real{0.1650}}
  >{\raggedright\arraybackslash}p{(\linewidth - 10\tabcolsep) * \real{0.1650}}
  >{\raggedright\arraybackslash}p{(\linewidth - 10\tabcolsep) * \real{0.1650}}@{}}
\toprule
\begin{minipage}[b]{\linewidth}\raggedright
\(\kappa a\)
\end{minipage} & \begin{minipage}[b]{\linewidth}\raggedright
\(\rho_{\max}\)
\end{minipage} & \begin{minipage}[b]{\linewidth}\raggedright
Original assembly
\end{minipage} & \begin{minipage}[b]{\linewidth}\raggedright
Alternate assembly
\end{minipage} & \begin{minipage}[b]{\linewidth}\raggedright
Cutoff \(10^{-10}\)
\end{minipage} & \begin{minipage}[b]{\linewidth}\raggedright
Cutoff \(10^{-14}\)
\end{minipage} \\
\midrule
2.2 & 240 & {[}\(-174.131\), \(-171.452\){]} & {[}\(-174.130\), \(-171.449\){]} & {[}\(-174.65\), \(-168.70\){]} & {[}\(-174.02\), \(-172.03\){]} \\
2.2 & 960 & {[}\(-174.133\), \(-171.454\){]} & {[}\(-174.133\), \(-171.450\){]} & {[}\(-174.65\), \(-168.72\){]} & {[}\(-174.03\), \(-172.02\){]} \\
3 & 240 & {[}\(113.859\), \(116.977\){]} & {[}\(113.860\), \(116.982\){]} & {[}\(113.33\), \(119.66\){]} & {[}\(113.97\), \(116.52\){]} \\
3 & 960 & {[}\(113.857\), \(116.983\){]} & {[}\(113.857\), \(116.987\){]} & {[}\(113.33\), \(119.67\){]} & {[}\(113.96\), \(116.53\){]} \\
\bottomrule
\end{tabular}
\end{center}

\section{Structure-factor theory}\label{structure-factor-theory}

Ronis's zero-shear configurational viscosity follows from a fluctuating diffusion equation with the de Gennes narrowing \(D_k=D_s/S_0(k)\), the first-order shear distortion of the structure factor and the stress of the potential \citep[Eqs. (10), (11), (13b), (14a)]{ronis1986}. In our units it reads
\begin{equation}
\frac{\Delta\eta}{\eta_s}=-\frac{n_p}{20\pi}\int_0^\infty k^2\,\tilde u'(k)\,S_0(k)S_0'(k)\,dk ,
\end{equation}
where \(\tilde u\) is the Fourier transform of the potential; for the screened-Coulomb transform one integration by parts gives Ronis's Eq. (14a). The dilute structure factor is \(S_0=1+n_p\tilde h\) with \(h=m+n_pwH+O(n_p^2)\). With \(\tilde f'(k)=-4\pi\int\rho^3fj_1(k\rho)\,d\rho\) and the closure relation of spherical Bessel functions, \(\int_0^\infty k^2\tilde A'(k)\tilde B'(k)\,dk=8\pi^3\int_0^\infty\rho^4A(\rho)B(\rho)\,d\rho\). The expansion of the expression in \(\phi\) therefore gives
\begin{equation}
c_2^{\rm R}=-\frac{9}{40}\int_0^\infty\rho^4u\,m\,d\rho,\qquad
c_3^{\rm R}=-\frac{27}{160\pi}\int_0^\infty\rho^4u\,H\left(w+\tfrac12\right)d\rho .
\end{equation}
These are the virial coefficients implied by Ronis's expression with the exact dilute structure factor. Ronis evaluated the expression with structure factors from the hypernetted-chain closure at finite density, which this comparison does not use.

At weak coupling the expression is accurate. For \(u=\epsilon\exp[-(\rho/2)^2]\), \(c_2^{\rm R}\) differs from the pair coefficient of the two-body Smoluchowski solution by \(-2.5\times10^{-5}\), \(-4.9\times10^{-5}\), \(-9.6\times10^{-5}\) and \(-1.9\times10^{-4}\) relative at \(\epsilon=0.005\), 0.01, 0.02 and 0.04. The corresponding \(c_3^{\rm R}/\epsilon^3\) are −9.7650, −9.7356, −9.6771, −9.5617. Linear extrapolation from the two smallest amplitudes gives −9.7944. For this Gaussian, \(H/\epsilon^2\to(2\pi)^{3/2}\exp(-\rho^2/8)\) as \(\epsilon\to0\). Substitution into the cubic integral gives \(\lim_{\epsilon\to0}c_3^{\rm R}/\epsilon^3=-9\sqrt{3}\pi/5\approx-9.79452\). The three-body cluster terms give \((c_3^K+KX)/\epsilon^3=-9.670\) and −9.548 at \(\epsilon=0.02\) and 0.04, extrapolating to −9.79, while \(KD\) is of order \(\epsilon^4\). The cluster extrapolation thus agrees with the analytic limit of the structure-factor expression to the precision of the extrapolation.

At the contact energies of the main text the expression departs sharply from the three-body results (Table S3). Its pair coefficient exceeds the two-body value many-fold, and for \(\kappa a\ge2\) its cubic coefficient is of order \(-10^5\) where the three-body value is of order \(10^2\) or smaller. At pair order the shear distortion of the structure factor relaxes by free diffusion within the expression, since \(D_s/S_0(k)\to D_s\) as \(n_p\to0\), and the stress is evaluated with the bare potential; both are accurate to leading order in the potential and not where the repulsion excludes a core.

Without hydrodynamic interactions the mode-coupling stress relaxation function of \citet[Eq. (40)]{banchio1999} is \(\Delta\eta(t)=(k_BT/60\pi^2)\int_0^\infty k^4[S_0'(k)/S_0(k)]^2[S(k,t)/S_0(k)]^2\,dk\). Banchio et al.~note that Verberg and co-workers \citep{verberg1997} evaluated it with a simple exponential \(S(k,t)\) instead of the self-consistent solution. With \(S(k,t)=S_0(k)\exp[-k^2D_0t/S_0(k)]\) the time integral gives
\begin{equation}
\frac{\Delta\eta}{\eta_s}=\frac{1}{20\pi}\int_0^\infty k^2\,\frac{S_0'(k)^2}{S_0(k)}\,dk ,
\end{equation}
and the dilute structure factor above gives
\begin{equation}
c_2^{\rm M}=\frac{9}{40}\int_0^\infty\rho^4m^2\,d\rho,\qquad
c_3^{\rm M}=\frac{27}{1280\pi^4}\left[16\pi^3\int_0^\infty\rho^4m\,w\,H\,d\rho-\int_0^\infty k^2\,\tilde m\,\tilde m'^2\,dk\right].
\end{equation}
For hard spheres \(c_2^{\rm M}=36/25\), as in their Eq. (55), against the exact 12/5. The cubic term is a closure: the memory function of the self-consistent theory is of first order in density, contributes at the same order and is omitted here. For the screened model \(c_2^{\rm M}/c_2\) is 0.52--0.53 at every state of Table S3 and of the equal-\(c_2\) family. At \(G=300\), \(c_3^{\rm M}\) changes sign between \(\kappa a=2\) and 2.5 and stays between 74 and 80 for \(\kappa a=2.5\)--2.75, where the three-body value changes sign (Table S3). In the equal-\(c_2\) family it is −43, +24, +78, +123 and +162 at \(\kappa a=2.2\), 2.4, 2.6, 2.8 and 3, so it also varies at fixed pair coefficient and changes sign, between 2.2 and 2.4, while the three-body coefficient changes sign near 2.6 (main Table 1).

In real space, with \(H=m*m\) the self-convolution of the Mayer function above, the same closure reads
\[c_2^{\rm M}=\frac{9}{40}\int_0^\infty r^4m^2\,dr,\qquad
c_3^{\rm M}=\frac{27}{320\pi}\int_0^\infty r^4mH(4w-1)\,dr.\]
For repulsion \(H\ge0\) and \(m\le0\), so separations where \(u>\log4\) contribute positively to this single integrand and those where \(u<\log4\) negatively; the split is not a decomposition into separately measurable stresses. At \(G=300\), \(\kappa a=2.5\) the sine-transform and radial-convolution routes give \(c_3^{\rm M}=74.09473\), with a difference between the tested meshes of about \(2.3\times10^{-8}\) and signed pieces of about \(+562.41\) and \(-488.32\); Table S3 lists 74.1. Each closure must be combined with its own pair coefficient when a cubic coefficient is extracted from a fit. The closure value is evaluated at fixed parameters and is distinct from full mode-coupling dynamics and from the direct stress.

\begin{table}[!htbp]
\small
\noindent \textbf{Table S3. Pair and cubic coefficients implied by Ronis's expression, and cubic coefficients of the single-exponential mode-coupling expression, for screened-Coulomb spheres, compared with the two-body pair coefficient and the three-body endpoints.} \(G=300\), constant mobility.

\smallskip
\noindent\begin{tabular}{@{}
  >{\raggedright\arraybackslash}p{(\linewidth - 14\tabcolsep) * \real{0.1238}}
  >{\raggedleft\arraybackslash}p{(\linewidth - 14\tabcolsep) * \real{0.1238}}
  >{\raggedleft\arraybackslash}p{(\linewidth - 14\tabcolsep) * \real{0.1238}}
  >{\raggedleft\arraybackslash}p{(\linewidth - 14\tabcolsep) * \real{0.1238}}
  >{\raggedleft\arraybackslash}p{(\linewidth - 14\tabcolsep) * \real{0.1238}}
  >{\raggedleft\arraybackslash}p{(\linewidth - 14\tabcolsep) * \real{0.1238}}
  >{\raggedleft\arraybackslash}p{(\linewidth - 14\tabcolsep) * \real{0.1238}}
  >{\raggedleft\arraybackslash}p{(\linewidth - 14\tabcolsep) * \real{0.1238}}@{}}
\toprule
\begin{minipage}[b]{\linewidth}\raggedright
\(\kappa a\)
\end{minipage} & \begin{minipage}[b]{\linewidth}\raggedleft
\(c_2\)
\end{minipage} & \begin{minipage}[b]{\linewidth}\raggedleft
\(c_2^{\rm R}\)
\end{minipage} & \begin{minipage}[b]{\linewidth}\raggedleft
\(c_2^{\rm R}/c_2\)
\end{minipage} & \begin{minipage}[b]{\linewidth}\raggedleft
\(c_3\) lower
\end{minipage} & \begin{minipage}[b]{\linewidth}\raggedleft
\(c_3\) upper
\end{minipage} & \begin{minipage}[b]{\linewidth}\raggedleft
\(10^{-4}c_3^{\rm R}\)
\end{minipage} & \begin{minipage}[b]{\linewidth}\raggedleft
\(c_3^{\rm M}\)
\end{minipage} \\
\midrule
1 & \(1064\) & \(5410\) & \(5.09\) & \(-35746\) & \(-35598\) & \(-64.86\) & \(-1.93\times10^{4}\) \\
2 & \(153.1\) & \(2708\) & \(17.7\) & \(-378.9\) & \(-376.4\) & \(-9.757\) & \(-50.2\) \\
2.5 & \(89.23\) & \(3049\) & \(34.2\) & \(-22.78\) & \(-21.68\) & \(-8.050\) & \(74.1\) \\
2.6 & \(81.54\) & \(3188\) & \(39.1\) & \(-0.30\) & \(0.66\) & \(-7.999\) & \(77.9\) \\
2.65 & \(78.08\) & \(3267\) & \(41.8\) & \(8.37\) & \(9.28\) & \(-8.000\) & \(78.9\) \\
2.75 & \(71.84\) & \(3444\) & \(47.9\) & \(21.82\) & \(22.63\) & \(-8.051\) & \(79.5\) \\
\bottomrule
\end{tabular}
\end{table}

\section{Additional states}\label{additional-states}

The equal-pair-viscosity states of main Figure 2 use contact energies chosen so that the pair coefficient equals its value at \(G=300\), \(\kappa a=2.6\), on the 200000-point pair grid; the root search leaves differences below \(10^{-8}\) in \(c_2\). Their endpoints are in main Table 1, and their components and modes are in the data record. The fixed-effective-charge path of main Table 1 uses \(G=300\,[3.6/(1+\kappa a)]^2\) and the saturated path \(G=300\,[\psi_{\rm sat}(\kappa a)/\psi_{\rm sat}(2.6)]^2\).

The screened-Coulomb family is covariant under a change of length scale. With \(t=\kappa a\,\rho\) and \(Q=2G\kappa a\,e^{2\kappa a}\), main Eq. (1) reads \(u=Q\,e^{-t}/t\). At fixed \(Q\) and constant mobility, Eq. (S1) keeps its form under \(\rho=t/\kappa a\) when \(f(\rho)=(\kappa a)^{-2}F_Q(t)\), so \(c_2=(\kappa a)^{-5}C_2(Q)\). In the triplet problem the source, the energy form and the trial modes, written in \(z_{ij}=2B/\rho_{ij}\), transform in the same way, and the six-dimensional relative volume contributes \((\kappa a)^{-6}\). Hence \(c_3^K\), \(KX\), \(KD\) and \(c_3\) all equal \((\kappa a)^{-8}\) times functions of \(Q\), and \(\kappa aB=[C_2(Q)/2.4]^{1/5}\). Only the quadrature meshes and the largest-side cutoff \(\rho_{\max}\) are not scale-covariant; the potential cutoffs are set by values of \(u\). Solving the pair problem at \(\kappa a=2\), 2.6 and 3.2 with \(Q\) fixed gives \((\kappa a)^5c_2\) equal to within \(7\times10^{-11}\) relative.

For each root \(Q_*\) of \(C_3\), the corresponding zero of \(c_3\) follows \(\kappa a=\tfrac12W(Q_*/G)\), with \(W\) the Lambert function. Scaling alone leaves the number of roots undetermined. Using \(\kappa a\approx2.6\) for the observed crossing at \(G=300\) gives \(Q_*\approx2.83\times10^5\) and predicts crossings at \(\kappa a=3.590\), 3.067, 2.104 and 1.670 for \(G=30\), 100, 1000 and 3000, each inside its bracket in Table S4. Along the curve \(\kappa aB\) is constant, so the slope \(1+2\kappa aB\) of Table S4 equals its \(G=300\) value of about 11.5 up to the bracket width. The fixed-charge and saturated paths cross the same curve near \(G=300\), so they test the numerical endpoints rather than a separate rule.

To construct an additional matched state, we rescale the certified state of Sec. S8 to the target \(c_2^{\rm m}=81.53538\). This target agrees with the five numerical states in main Table 1 to within \(10^{-5}\). With true pair coefficient \(h\in[78.07955,78.07998]\) at \(G=300\), \(\kappa a=2.65\), the stretch \(s=(c_2^{\rm m}/h)^{1/5}\) maps \(u(\rho)\) to \(u(\rho/s)\), a screened-Coulomb potential with the same \(Q\), \(\kappa a'=2.65/s\) and \(G'=300\,s\,e^{2(2.65-\kappa a')}\). At the rescaled state, \(c_2(\kappa a',G')=c_2^{\rm m}\). The weak coefficient obeys
\[c_{3,\mathrm{weak}}(\kappa a',G')=s^8c_{3,\mathrm{weak}}(2.65,300)>2.96157\,(c_2^{\rm m}/78.07998)^{8/5}>3.174.\]
The last step uses exact rational arithmetic. The rescaled parameters are \(G'\approx316.76\) and \(\kappa a'\in[2.627145,2.627149]\).

The contact-energy scan used the 114/79 family and the endpoint rule of Sec. S2.2 at \(G=30\), 100, 1000 and 3000 (Table S4). Samples that bound a crossover were computed at \(\rho_{\max}=240\) and 960, and from 240 to 960 their raw endpoints change by at most 0.00088, 0.0031, 0.13 and 1.0 at the four contact energies, each far below the margin that sets the sign. At the two states with the smallest sign margins, \(G=30\), \(\kappa a=3.6\) and \(G=100\), \(\kappa a=3.05\), the one-at-a-time test of Sec. S2.3 was repeated with the settings of Table S1 and the 195/150 family: quadrature, mesh, pair-grid, weight-cutoff and largest-side changes move a raw endpoint by at most 0.0018 and 0.0050, and the cutoff \(10^{-14}\) and the larger family narrow both intervals. The cutoff \(10^{-10}\) raises the upper endpoints by +0.20 and +0.72; at \(G=100\), \(\kappa a=3.05\) the interval becomes \([-1.12,0.52]\), which contains zero. The continuum inequalities are valid in exact arithmetic; the tabulated finite-quadrature endpoints remain numerical (Sec. S2.3), this cutoff sensitivity applies to the 114/79 family. The 195/150 family gives numerical endpoints \([-0.9921,-0.2081]\) at cutoff \(10^{-10}\). Evaluated with the refined quadratures, the baseline optimal coefficients there change the correction energy by at most \(7.2\times10^{-4}\). A re-solve in 50-digit arithmetic on the assembled matrices reproduces the endpoints at all three cutoffs to \(6.1\times10^{-5}\) and gives \([-0.943,-0.343]\) without a cutoff, so the retained near-null directions are not an artefact of roundoff in the minimization. To close the margin at the base cutoff, rounding of the assembled matrix entries would have to reach \(3.8\times10^{-11}\) of each entry's Cauchy--Schwarz scale. That is more than 90 times the random-accumulation estimate \(u\sqrt n\) for the \(1.4\times10^{7}\) terms of an entry (\(u\) the unit roundoff) but below the worst-case bound \(nu\), so the sign of that state is supported, not certified. At the other contact energies only the largest side was varied, except at \(G=3000\), \(\kappa a=1.65\), where a refined radial mesh and the alternate discretization were also used and the upper endpoint becomes positive at cutoff \(10^{-10}\) (Table S4). The smallest sign margins are 0.09 (\(G=30\), \(\kappa a=3.6\)) and 0.15 (\(G=100\), \(\kappa a=3.05\)). The width of the endpoint interval near the zero grows with the contact energy, from about 0.3 at \(G=30\) to about 100 at \(G=3000\), as the cancellation between the superposition and source terms and the correction energy grows. The linear interpolation inside each bracket is descriptive.

\begin{table}[!htbp]
\small
\noindent \textbf{Table S4. Crossover of the cubic coefficient at other contact energies.} 114/79 family. Endpoints at the bracketing samples at eigenvalue cutoff \(10^{-12}\), rounded outward; slope \(1+2\kappa aB\) of the potential at the effective contact. Samples at \(\rho_{\max}=240\) and 960, except \(G=3000\), \(\kappa a=1.5\) (240 only). At cutoff \(10^{-10}\) the \(G=3000\) endpoints are \([-2261.25,-1915.87]\) at \(\kappa a=1.5\), \([-189.81,31.69]\) at 1.65 and \([583.39,728.29]\) at 1.8 (\(\rho_{\max}=960\) where computed), so only the bracket \((1.5,1.8)\) holds at both cutoffs.

\smallskip
\noindent\begin{tabular}{@{}
  >{\raggedright\arraybackslash}p{(\linewidth - 8\tabcolsep) * \real{0.1980}}
  >{\raggedright\arraybackslash}p{(\linewidth - 8\tabcolsep) * \real{0.1980}}
  >{\raggedright\arraybackslash}p{(\linewidth - 8\tabcolsep) * \real{0.1980}}
  >{\raggedright\arraybackslash}p{(\linewidth - 8\tabcolsep) * \real{0.1980}}
  >{\raggedright\arraybackslash}p{(\linewidth - 8\tabcolsep) * \real{0.1980}}@{}}
\toprule
\begin{minipage}[b]{\linewidth}\raggedright
\(G\)
\end{minipage} & \begin{minipage}[b]{\linewidth}\raggedright
Bracket in \(\kappa a\)
\end{minipage} & \begin{minipage}[b]{\linewidth}\raggedright
Negative sample
\end{minipage} & \begin{minipage}[b]{\linewidth}\raggedright
Positive sample
\end{minipage} & \begin{minipage}[b]{\linewidth}\raggedright
Slope
\end{minipage} \\
\midrule
30 & (3.45, 3.6) & {[}\(-2.22\), \(-1.92\){]} & {[}\(0.09\), \(0.37\){]} & 11.23--11.55 \\
100 & (3.05, 3.2) & {[}\(-0.98\), \(-0.15\){]} & {[}\(5.42\), \(6.16\){]} & 11.49--11.81 \\
300 & (2.5, 2.65) & {[}\(-22.99\), \(-19.69\){]} & {[}\(8.19\), \(10.91\){]} & 11.30--11.64 \\
1000 & (2, 2.15) & {[}\(-146.07\), \(-126.89\){]} & {[}\(41.53\), \(55.74\){]} & 11.29--11.63 \\
3000 & (1.5, 1.8) & {[}\(-2228.61\), \(-2067.63\){]} & {[}\(596.33\), \(665.43\){]} & 11.11--11.83 \\
3000, cutoff-sensitive & (1.65, 1.8) & {[}\(-169.96\), \(-65.58\){]} & {[}\(596.33\), \(665.43\){]} & 11.48--11.83 \\
\bottomrule
\end{tabular}
\end{table}

\section{Brownian dynamics}\label{brownian-dynamics}

The simulations use Euler--Maruyama updates \citep{ermak1978} in a periodic box with constant mobility. Following the Green--Kubo stress-correlation method \citep{heyesmitchell1994, lin2017}, our local estimator correlates a particle's pair virial at time zero with later virials of neighbors within \(R_{\rm loc}\) at time zero, and each pair virial is shared by its partners. The principal fits use \(N=10^5\) particles and integrate the stress correlation to a lag of \(5b_\eta^2/D_0\). Each run requested \(500b_\eta^2/D_0\) of sampling after equilibration, and all but one stopped at its wall-time cap before reaching it; the exception, at \(\kappa a=1\) and \(x=0.05\), completed the request. The realized durations are 40 to 371 \(b_\eta^2/D_0\) for the 63 runs at \(n=8\), 56 to 500 at \(\kappa a=1\), 55 to 274 for the 32 pooled runs at \(\kappa a=2\) and 29 to 141 for the paired-cutoff set. The data record lists the realized duration, steps, wall time and wall-cap stop of every run, with the seed in the run name; three \(\kappa a=1\) runs at \(x=0.25\) record their steps but not their duration. The fits use
\begin{equation}
y=y_0+c_3'x+c_4'x^2+\Delta t(\beta_0+\beta_1x).
\end{equation}
At \(\kappa a=2\) the wide-window set uses \(x=0.04\) to 0.25 and time steps from \(2.5\times10^{-4}\) to \(10^{-3}\,a^2/D_0\); the narrow-window set uses \(x=0.04\) to 0.15 at \(2.5\times10^{-4}\,a^2/D_0\). The primary \(\kappa a=2\) fits omit \(\beta_0\) and include it as a variant. Blocks of duration \(10b_\eta^2/D_0\) provide the statistical weights. The total error combines the statistical error and the largest change over pre-specified variants in quadrature, where the variants alter the concentration window, fit terms, intercept, cutoff or correlation time. A sign is decided when the estimate lies more than three total errors from zero.

The force cutoff, the stress-correlation cutoff \(R_{\rm loc}\) and the correlation lag are separate settings. The dynamics applies the pair force for \(\rho<\rho_c\) and none beyond, without a surface impulse, so its equilibrium weight is that of the continuous potential \(u(\rho)-u(\rho_c)\) inside \(\rho_c\). The fixed intercept \(y_0\) is the pair coefficient of this potential in the units of the fit. At \(n=8\) with \(\rho_c=4.5\) the shifted potential lowers \(c_2\) by 0.290\% relative to the full potential, and the fits define \(B\) from the 0.448\% value of the unshifted truncation; the consistent intercept is therefore \(y_0=2.4038\). The pre-specified analysis with this intercept gives \(c_3'=-2.533\pm0.064\), or \(c_3=-3.544\) with total error 0.25 (0.40 with all variants). The free-intercept variant gives \(2.3925\pm0.0054\), 2.1 standard errors below 2.4038, while the short-window pair test gives \(2.4068\pm0.0099\), 0.3 standard errors above it. For the same force law the raw three-body endpoints with the 195/150 family at \(\rho_{\max}=240\) shift by +0.234 at both endpoints relative to the full potential, from \([-3.6548,-3.6523]\) to \([-3.4212,-3.4186]\); with the inverse-power allowance of Sec. S2.2 the truncated endpoints are \([-3.4212,-3.4176]\), against \([-3.6548,-3.6513]\) for the full potential. Of this shift, \(c_3^K\) contributes +0.118 and \(KX\) +0.113, while \(KD\) changes by 0.003. Inside \(\rho_c\) the shifted potential raises the Mayer function by \(w(\rho)[e^{u(\rho_c)}-1]\approx0.0015\,w(\rho)\), close to \(u(\rho_c)=0.0015\) over most of the shell \(2<\rho<4.5\), and the cubic terms respond to this change of the second-virial integrals about twenty times more strongly than \(c_2\) (6.4\% against 0.29\%). At \(\kappa a=1\) (\(\rho_c=14\)) and \(\kappa a=2\) (\(\rho_c=9\)) the shift changes \(c_2\) by 0.045\% and 0.008\%, and the consistent intercepts differ from those used by less than \(2\times10^{-4}\); the \(\kappa a=1\) runs used \(B=3.382939\), whose pair coefficient equals that of the shifted potential to \(10^{-6}\) relative. The three-body endpoints (114/79, \(\rho_{\max}=240\)) shift by +0.024 and +0.004 in \(c_3'\), below a tenth of the quoted errors (0.28 and 0.158, Table S5).

Each run set and its decision appear in Table S5. Thirty exploratory fits at \(n=8\) span −4.37 to −3.24 in \(c_3\) with intercept 2.4, and changing the concentration window dominates the final sensitivity.

\begin{table}[!htbp]
\small
\noindent \textbf{Table S5. Brownian-dynamics decisions without HI.} Screened-Coulomb runs use \(G=300\). Statistical errors and total errors are identified separately where available.

\smallskip
\noindent\begin{tabular}{@{}
  >{\raggedright\arraybackslash}p{(\linewidth - 4\tabcolsep) * \real{0.3300}}
  >{\raggedright\arraybackslash}p{(\linewidth - 4\tabcolsep) * \real{0.3300}}
  >{\raggedright\arraybackslash}p{(\linewidth - 4\tabcolsep) * \real{0.3300}}@{}}
\toprule
\begin{minipage}[b]{\linewidth}\raggedright
State and fit
\end{minipage} & \begin{minipage}[b]{\linewidth}\raggedright
Estimate
\end{minipage} & \begin{minipage}[b]{\linewidth}\raggedright
Reading at the three-error criterion
\end{minipage} \\
\midrule
\(n=8\), \(N=2000\), cutoff \(5a\) & \(c_3=-2.1\pm0.9\), quartic fitted & Inconclusive. The larger runs below do not reproduce this offset. \\
\(n=8\), 45 runs, intercept 2.4 & \(c_3=-3.34\pm0.40\) total & Error and gap criteria met narrowly. Total error 0.3986 against 0.40. \\
\(n=8\), 63 runs, force-consistent intercept & \(c_3=-3.544\pm0.090\) statistical & Step-size test met. Total error 0.25 against reference 0.20, or 0.40 with wider variants. \\
\(\kappa a=1\), 30 runs & \(c_3'=-1.92\pm0.28\) & The fit form of the \(\kappa a=2\) case gives −1.69 with total error 0.30. \\
\(\kappa a=2\), wide-window set, 16 runs & \(c_3'=-0.685\pm0.122\) statistical & Total error 0.308. Sign inconclusive at three total errors. \\
\(\kappa a=2\), 32 runs, \(10b_\eta\) & \(c_3'=-0.776\pm0.076\) statistical & Total error 0.158. Negative at three errors at this cutoff. Step-size shift exceeds 0.1. \\
Same pool, \(12b_\eta\) & \(c_3'=-0.655\pm0.110\) statistical & Total error 0.427. Sign inconclusive. \\
\(\kappa a=2\), paired-cutoff set, 16 runs & \(s_{12\to16}=+0.133\pm0.093\) & Paired linear shift. Consistent with zero within two errors. \\
\bottomrule
\end{tabular}
\end{table}

For the pooled \(10b_\eta\) fit, the pair check gives a free intercept \(2.417\pm0.026\). The \(\beta_0\) variant changes \(c_3'\) by 0.139, exceeding the 0.1 threshold for the step-size flag. The step-ladder cells agree within one statistical standard deviation. At \(12b_\eta\) the three-error interval extends above zero. All 78 well-posed exploratory fits are negative, and 17 others are underdetermined. The \(\kappa a=1\) to 2 trend from the pooled fit is \(+0.916\pm0.342\), below the three-error criterion.

For the paired-cutoff set the paired fit is \(\Delta y=sx\) over \(0.04\le x\le0.10\). The shifts are \(+0.047\pm0.054\) from 12 to \(14b_\eta\) and \(+0.088\pm0.063\) from 14 to \(16b_\eta\). The \(12\to16\) shift is consistent with zero within two errors, which also allows a shift of 0.3. With a quadratic term in \(\Delta y\), the fitted linear coefficient becomes \(+0.623\pm0.324\). Adding the linear shift to the pooled \(12b_\eta\) value gives −0.522, with statistical error 0.144 and total error 0.437; with the quadratic-term shift the estimate is about −0.03. Against the upper endpoint the linear-shift estimate gives \(z\approx-0.24\) with the statistical error. These comparisons leave cutoff convergence open.

A test on the positive side of the sign change is best placed where \(c_3'\) is large. At \(G=300\) the 114/79 endpoints at \(\rho_{\max}=240\) are {[}47.77, 48.93{]} at \(\kappa a=3.5\) and {[}32.74, 33.24{]} at \(\kappa a=5\), so that \(c_3'\approx\) 0.48 and 0.93. At \(\kappa a=5\) a three-error decision needs a total error near 0.31, about twice the 0.158 reached by the 32-run pool at \(\kappa a=2\).

\section{Mobility checks}\label{mobility-checks}

With \(\lambda\) the hydrodynamic radius in units of \(a\), the off-diagonal RPY tensor at \(\rho\ge2\lambda\) is
\begin{equation}
M_{ij}=\frac{3\lambda}{4\rho}
\left[(I+\boldsymbol n\boldsymbol n^{\mathsf T})
+\frac{2\lambda^2}{3\rho^2}(I-3\boldsymbol n\boldsymbol n^{\mathsf T})\right] .
\end{equation}
The diagonal tensor is \(I\). For an inverse-power shell \(u=(\rho_0/\rho)^n\), let \(\xi=2\lambda/\rho_0\) denote the ratio of hydrodynamic radius to nominal shell radius. At \(n=288\) and \(\xi=0.05\), 0.10 and 0.20, the pair factors are 1.02565, 1.05278 and 1.11196. The excluded-shell series \(1+\xi/2+31\xi^2/112\) gives 1.02569, 1.05277 and 1.11107. For the \(n=96\) triplet control, quadratic fits through \(\xi=0\), 0.05 and 0.10 give relative cubic slopes 0.47799, 0.46882 and 0.46562 with 76, 104 and 138 modes, and a geometric extrapolation in the mode count gives 0.4639. The 2.7\% spread measures the family dependence of this control at \(n=96\); the corresponding error for screened Coulomb requires a separate calculation. At \(n\ge192\) the fixed pair grid in the triplet calculation under-resolves the superposition term, so the triplet mobility control stops at \(n=96\). Main Figure 3 shows only calculations without HI.

The RPY tensor above holds for \(\rho\ge2\lambda\), and no calculation needs its overlap form. The \(n=288\) pair control starts at \(u=35\). For the triplet calculations, the pair solves start at \(u=60\) and the triangle quadrature retains only configurations with each pair potential below 35. For the screened-Coulomb rows of Table S6, \(G\ge100\) and \(\lambda\le1\) give \(u(2\lambda)\ge G>60\), so every retained separation exceeds \(2\lambda\). For the \(n=96\) control, \(\rho_0=2\) and \(\xi=\lambda\). The retained separations exceed 1.91, against \(2\lambda\le0.4\). The second-longest side is capped at 40 in units of \(a\).

The finite-family shifts (Table S6) are of the size of the no-HI change on enlarging the family at \(\kappa a=0.5\), \(G=300\). For screened spheres we define \(\xi=\lambda a/b_\eta\). The \(G=300\) rows at \(\kappa a=2\) and 3 give \(\xi\approx0.44\) and 0.53 at \(\lambda=1\), beyond the small-\(\xi\) benchmark. Their shifts are about 44\% of \(|c_3|\) at \(\kappa a=2\) and larger than \(|c_3|\) at \(\kappa a=3\), while the indicative coefficients keep opposite signs. An upper endpoint and dynamical checks with HI remain open.

\begin{table}[!htbp]
\small
\noindent \textbf{Table S6. Pair ratios and cubic shifts with the far-field mobility.} The shifts use the same 76 trial modes at \(\lambda\) and zero, with total degree 3 to 8 and every pair sum at least 1. For ordered sides \(\rho_1\le\rho_2\le\rho_3\), the quadrature imposes \(\rho_2\le L\) and \(\rho_3\le\rho_2+\rho_1\le 2L\). At \(G=300\), \(L=200\), 100, 60 and 50 for \(\kappa a=0.5\), 1, 2 and 3, respectively. At \(\kappa a=1\), \(L=100\) for \(G=100\) and 120 for \(G=1000\). Pair-sum-1 modes have finite energy only on such finite domains (Sec. S1.3), so the shifts are same-family, finite-domain differences. The displayed \(c_3\) adds the shift to the no-HI Ritz value of the 138-mode family (total degree up to 10, every pair sum at least 1) at the same \(G\) and \(\kappa a\). \(\lambda=1\) is the physical hydrodynamic radius; smaller \(\lambda\) are parametric.

\smallskip
\noindent\begin{tabular}{@{}
  >{\raggedright\arraybackslash}p{(\linewidth - 10\tabcolsep) * \real{0.1650}}
  >{\raggedright\arraybackslash}p{(\linewidth - 10\tabcolsep) * \real{0.1650}}
  >{\raggedright\arraybackslash}p{(\linewidth - 10\tabcolsep) * \real{0.1650}}
  >{\raggedright\arraybackslash}p{(\linewidth - 10\tabcolsep) * \real{0.1650}}
  >{\raggedright\arraybackslash}p{(\linewidth - 10\tabcolsep) * \real{0.1650}}
  >{\raggedright\arraybackslash}p{(\linewidth - 10\tabcolsep) * \real{0.1650}}@{}}
\toprule
\begin{minipage}[b]{\linewidth}\raggedright
\(G\)
\end{minipage} & \begin{minipage}[b]{\linewidth}\raggedright
\(\kappa a\)
\end{minipage} & \begin{minipage}[b]{\linewidth}\raggedright
\(\lambda\)
\end{minipage} & \begin{minipage}[b]{\linewidth}\raggedright
\(c_2(\lambda)/c_2(0)\)
\end{minipage} & \begin{minipage}[b]{\linewidth}\raggedright
\(\Delta c_3\)
\end{minipage} & \begin{minipage}[b]{\linewidth}\raggedright
\(c_3(\lambda)\)
\end{minipage} \\
\midrule
100 & 1 & 1 & 1.1721 & \(+186\) & \(-1.61\times10^{4}\) \\
300 & 0.5 & 1 & 1.0847 & \(-2.43\times10^{3}\) & \(-2.53\times10^{6}\) \\
300 & 1 & 0.5 & 1.0686 & \(+516\) & \(-3.52\times10^{4}\) \\
300 & 1 & 1 & 1.1488 & \(+1.19\times10^{3}\) & \(-3.46\times10^{4}\) \\
300 & 2 & 0.25 & 1.0522 & \(+35.7\) & \(-344\) \\
300 & 2 & 0.5 & 1.1108 & \(+74.5\) & \(-305\) \\
300 & 2 & 1 & 1.2521 & \(+165\) & \(-215\) \\
300 & 3 & 1 & 1.3330 & \(+56.3\) & \(96.4\) \\
1000 & 1 & 1 & 1.1292 & \(+4.85\times10^{3}\) & \(-6.29\times10^{4}\) \\
\bottomrule
\end{tabular}
\end{table}

\section{Dilution estimates}\label{dilution-estimates}

\subsection{Ionic strength}\label{ionic-strength}

Let \(q_Z=Z\ell_B/a\) be the dimensionless charge. For 1:1 electrolyte at fixed added salt and fixed effective \(Z\), \((\kappa a)^2=(\kappa_s a)^2+3q_Z\phi\), with the salt concentration referred to the total volume. Referring it to the solvent volume adds \((\kappa_s a)^2\phi\), which is 4\% to 16\% of the counterion term for \(\kappa a=1\) to 3. In the notation of the main-text chain rule the pair coefficient then contributes
\begin{equation}
\Delta c_{3,\mathrm{ion}}
=\left(\frac{\partial c_2}{\partial(\kappa a)}\right)_Z\frac{3q_Z}{2\kappa_s a}.
\end{equation}
The derivative includes the change of \(G\) at fixed \(Z\). For \(G=300\), \(\ell_B/a=0.036\), its ratio to the no-HI cubic term is 0.66, 1.54 and 6.71 at \(\kappa a=0.5\), 1 and 2. Between \(\kappa a=2.5\) and 2.75 the term is about −1030 to −709, while the computed \(|c_3|\) is at most 23. At \(\kappa a=3\) it opposes the positive no-HI estimate. With a saturated effective charge the derivative changes, since \(Z\) then follows \(\kappa a\); at \(\kappa a=2.6\) the saturated \(G\) varies by about 0.9\% per 0.1 in \(\kappa a\), against 5.6\% at fixed \(Z\).

For mixing a dialyzed stock at \(\phi_0=0.1/B^3\) with its serum, define \(r_0=3q_Z\phi_0/(\kappa_s a)^2\) and \(f=\phi/\phi_0\). In the ideal monovalent Donnan calculation the stock has \(\kappa_0^2/\kappa_s^2=\sqrt{1+r_0^2}\), and linear mixing of free ions gives
\begin{equation}
\kappa(f)^2/\kappa_s^2=1+f(\sqrt{1+r_0^2}-1)\simeq1+\tfrac12 f r_0^2 .
\end{equation}
The slope is smaller than the fixed-salt slope by about \(r_0/2\). The three ratios become 0.018, 0.055 and 0.290. Between \(\kappa a=2.5\) and 2.75 the reduced term is about −46 to −32, still larger than the computed \(|c_3|\). These are finite-window estimates for this stock preparation. Separate equilibration of each dilution with a reservoir would give a leading Donnan excess proportional to \(\phi^2\) and modify the pair contribution at quartic order.

The weakly nonlinear Poisson--Boltzmann estimate gives a viscosity correction of order 1\% of \(c_3\) for selected points away from zero. It evaluates the quartic electrostatic term using linear potentials that can be large near the surface, and with \(\psi\approx4.6\) at the main-text state it is an order-of-magnitude diagnostic. Measured triplet potentials in deionized suspensions and calculated nonlinear triplet forces motivate this limitation \citep{brunner2004, russ2002, dobnikar2004}. Charge regulation \citep{merrill2009}, primary electroviscosity \citep{rubiohernandez2004}, size dispersion and shear calibration also affect an experimental fit.

\subsection{Statistical design and quartic term}\label{statistical-design-and-quartic-term}

In excluded-volume units \(x=\phi B^3\), the coefficients of \(x^2\) and \(x^3\) are \(A_2=c_2/B^6\) and \(A_3=c_3/B^9\). For equally spaced nonzero \(x_i=i x_{\max}/N\), let \(V_{ij}=x_i^j\), with \(j=1,\dots,J\). Use \(J=3\) for a known quartic and \(J=4\) when fitting it. Equal independent absolute noise \(\sigma\) gives statistical error \(\sigma\sqrt{[(V^{\mathsf T}V)^{-1}]_{33}}\) on \(A_3\). This is an example at a matched count; adding valid points reduces the amplification.

At \(\kappa a=1\), \(G=300\), the constant-mobility estimates are \(c_3'=-1.92\pm0.28\) and \(c_4'=+7.2\pm1.0\) from one fit. The quartic uncertainty exceeded 0.5, and analysis variants give \(c_4'=5.7\) to 11.8. At \(x_{\max}=0.1\), an omitted quartic projects onto the cubic term with coefficient about 0.20, so a subtracted quartic with uncertainty 1.0 in \(c_4'\) contributes about 0.20 in \(c_3'\). At \(\kappa a=2\), the pooled \(10b_\eta\) fit gives \(c_4'=11.59\pm0.58\) statistically, and the quartic term at \(x=0.1\) exceeds the cubic magnitude of that fit. The quartic with HI remains uncomputed.

The requirements of Table S7 use \(A_3=-1.92/3.383\), so that the cubic and quartic values come from the same fit. Testing against zero differs from testing against the positive hard-sphere mapping. These requirements use the stated noise model and assume an error-free subtracted quartic where applicable.

\begin{table}[!htbp]
\small
\noindent \textbf{Table S7. Conditional noise requirements at \(\kappa a=1\), \(G=300\).} Each calculation uses eight samples and \(x_{\max}=0.1\). Noise is in absolute units of viscosity ratio.

\smallskip
\noindent\begin{tabular}{@{}
  >{\raggedright\arraybackslash}p{(\linewidth - 4\tabcolsep) * \real{0.3300}}
  >{\raggedright\arraybackslash}p{(\linewidth - 4\tabcolsep) * \real{0.3300}}
  >{\raggedright\arraybackslash}p{(\linewidth - 4\tabcolsep) * \real{0.3300}}@{}}
\toprule
\begin{minipage}[b]{\linewidth}\raggedright
Target
\end{minipage} & \begin{minipage}[b]{\linewidth}\raggedright
Quartic
\end{minipage} & \begin{minipage}[b]{\linewidth}\raggedright
Per-point noise
\end{minipage} \\
\midrule
10\% error on the cubic coefficient & Known & \(4.8\times10^{-6}\) \\
10\% error on the cubic coefficient & Fitted & \(5.7\times10^{-7}\) \\
Three-error separation from zero & Known & \(1.6\times10^{-5}\) \\
Three-error separation from hard spheres & Known & \(3.1\times10^{-5}\) \\
\bottomrule
\end{tabular}
\end{table}

\section{Additional dynamic evidence and the positive weak-problem certificate}\label{additional-dynamic-evidence-and-the-positive-weak-problem-certificate}

A four-state many-particle simulation set gave the following \(c_3'\) estimates with operational total errors (statistical uncertainty combined with the largest specified variant shift, not calibrated coverage intervals):

\begin{center}
\small
\begin{tabular}{@{}
  >{\raggedright\arraybackslash}p{(\linewidth - 6\tabcolsep) * \real{0.2475}}
  >{\raggedleft\arraybackslash}p{(\linewidth - 6\tabcolsep) * \real{0.2475}}
  >{\raggedleft\arraybackslash}p{(\linewidth - 6\tabcolsep) * \real{0.2475}}
  >{\raggedright\arraybackslash}p{(\linewidth - 6\tabcolsep) * \real{0.2475}}@{}}
\toprule
\begin{minipage}[b]{\linewidth}\raggedright
\(\kappa a\)
\end{minipage} & \begin{minipage}[b]{\linewidth}\raggedleft
Estimate
\end{minipage} & \begin{minipage}[b]{\linewidth}\raggedleft
Operational total error
\end{minipage} & \begin{minipage}[b]{\linewidth}\raggedright
Numerical range of \(c_3'\)
\end{minipage} \\
\midrule
2.5 & 0.487 & 2.876 & \([-0.0700,-0.0666]\) \\
2.6 & 4.079 & 8.150 & \([-0.0010,0.0023]\) \\
2.65 & -1.056 & 3.956 & \([0.0319,0.0353]\) \\
5 & 0.480 & 3.483 & \([0.918,0.932]\) \\
\bottomrule
\end{tabular}
\end{center}

All four estimates remain inconclusive at the three-total-error threshold. Sampling lasted 80 or 160 effective-radius diffusion units, with two runs per concentration cell; realized ramped equilibration was 8.81 rather than the nominal 10. At \(\kappa a=2.6\), \(\chi^2/\mathrm{dof}=16.5/8\). Refitting with the finite-step pair intercepts in place of the continuum ones (lag 5) moves the fitted \(c_3'\) by approximately 0.07--0.085, although the intercepts themselves differ by less than 0.01; this sensitivity remains relevant. Three-particle source-correlation estimates at \(\kappa a=5\), \(19.2\pm1.8\) and \(22.1\pm3.4\), concern a different estimator and carry Monte Carlo sampling errors only; they are not viscosity fits.

The weak Green identity uses
\[\int\Phi AF-\int FA\Phi=\oint 2w(F\partial_\nu\Phi-\Phi\partial_\nu F),\qquad A=-2\nabla\cdot(w\nabla).\]
Its boundary sign must agree with the pair-flux term. For inverse-power repulsion, \(f=Cr^{-3}+O(r^{2-n})\) gives \((r^3f)'=O(r^{4-n})\), so the convolution boundary integrand is \(O(r^{4-2n})\), integrable for the stated \(n\ge6\). The convolution identity alone is kinematic; the pair-adjoint reduction requires the hierarchy and remote condition. No completeness of the polynomial trial family is asserted.

The positive weak-problem certificate concerns \(G=300\), \(\kappa a=2.65\). It encloses \(c_3^K+K[X+2\ell(v)-\mathcal E(v,v)]\) for one admissible trial field \(v\), an 18-term symmetrized inverse-power tensor field, in directed interval arithmetic. By the Ritz inequality this quantity bounds \(c_{3,\mathrm{weak}}\) from below. The pair input is a frozen Hermite trace on 16,384 elements whose squared energy error is bounded by \(1.58\times10^{-9}\) through a residual certificate; it gives \(c_2\in[78.07955,78.07998]\).

The compact region, with shortest side 2.5625 to 40 and side ratios up to \(2^{16}\), is divided into 96 bands. Order-12 Gauss rules evaluate the integrand at 2,344,896 nodes with the pair enclosures, and analytic remainder bounds add at most 0.0597. The soft core, the region where all sides exceed 40 and the region of larger side ratios add at most 0.1046 in absolute value. The enclosure of the trial value is \([2.96157,7.48478]\). Its lower end bounds \(c_{3,\mathrm{weak}}\); its upper end bounds only the trial value, not the coefficient. The data record holds the scripts, frozen inputs and band results, and two commands recheck the pair certificate and re-add the bands, reproducing the lower end 2.961576807853532. No corresponding certificate exists on the negative side.

\subsection{Cartesian pair stress calibration and its uncertainty}\label{cartesian-pair-stress-calibration-and-its-uncertainty}

This check uses a separate calibration potential, not the force law of the simulations of Table S5: the screened potential at \(G=300\), \(\kappa a=2.5\), cut at \(r_c=7\) and shifted so that potential and force are continuous there, \(u_{\rm cal}=u-u(r_c)-(r-r_c)u'(r_c)\) for \(r<r_c\) and zero beyond. We propagated 65,536 independently initialized Cartesian relative-pair paths in 16 fixed seeds, with relative diffusivity 2, paired time steps \(0.00025\) and \(0.0005\) and final time \(T=1\) in units of \(a^2/D_0\). The drift and three off-diagonal virial components are evaluated by the force and stress routine of the many-particle simulations. Initial radii are importance sampled from \(r^2 e^{-u}h/Z\), with \(h=-ru'\) and \(Z=\int r^2e^{-u}h\,dr\) for \(u=u_{\rm cal}\), and initial directions are isotropic; this is an equilibrium pair integral rather than stationary sampling of a finite periodic many-particle box.

For an initially isotropic pair, the exact coefficient of the trajectory integral is \(27Z/4\) multiplying the average of the three shear-channel products divided by the initial \(h\). Equivalently, rotational averaging replaces the channel product by \(h(r_t)P_2(\widehat r_0\cdot\widehat r_t)/15\). Both estimators use the same underlying paths; they are correlated checks, not two independent ensembles.

The measured functional is the time integral of the stress correlation weighted by \(e^{-st}\) up to \(T\), at rates \(s=1\) and 30. At \(T=1\), the three-channel estimator gives \(47.43718\pm0.13052\) at \(s=1\) and \(7.149937\pm0.025688\) at \(s=30\), where uncertainties are across-seed sampling standard errors. The deterministic finite-time targets are 47.816551 and 7.152452. The \(s=1\) discrepancy is \(-2.907\) sampling standard errors and remains part of the record. The rotational estimator gives \(47.60037\pm0.13868\) and \(7.162457\pm0.029094\), or \(-1.559\) and \(+0.344\) standard errors from those targets. The rotational estimator is a diagnostic on the same paths, not an independent test.

At \(T=1\) the paired fine-minus-coarse shifts of the three-channel estimator are \(0.0050910\pm0.0001693\) and \(0.0003239\pm0.0000655\). These nonzero discretization effects are distinct from the sampling errors. The routine also passes a direct virial-tensor identity check at a prescribed nonaxial displacement. These results check normalization and reveal finite-time and sampling limitations. They do not establish many-body equilibration, a controlled cubic intercept, hard-contact local time, or hydrodynamic stress.

\subsection{Matched one-range operator regression}\label{matched-one-range-operator-regression}

An independent NumPy implementation of the analytic trial gradients and Laplacians was compared with the archived one-range \(G=300,\kappa a=2.6\) assembly. Five degree-at-most-four modes use exactly the archived 168,872 ray nodes, largest-side cutoff 240, potential cap 35, weight cutoff 32.2 and 200,000-point pair solution. Scaled Gram and residual-matrix differences are below \(3.7\times10^{-16}\); source-vector and source-norm differences are below \(2.4\times10^{-16}\). A finite-difference divergence check of the analytic Laplacian has maximum discrepancy \(3.85\times10^{-10}\) at the prescribed noncollinear configuration. The fixed regression tolerance was \(10^{-9}\).

This validates that implementation on the retained nodal problem, including the residual blocks; it does not certify continuum quadrature, remote tails or a dynamic viscosity sign. The pair solution, physical source and ray quadrature are shared. In the endpoint-only exploratory trials the ordered-coordinate parameter \(R\) limits the second-largest side, so their domains can include a largest side above \(R\) and differ from the largest-side cutoff used here; comparisons of domains need the same largest-side restriction or the matched ray construction.

\end{document}